\documentclass[11pt,a4paper]{article}
\usepackage[left=24.0mm,right=24.0mm,top=25.5mm,bottom=25.5mm,headheight=15pt,headsep=6mm,footskip=12mm]{geometry}
\usepackage{amsmath}
\usepackage{graphicx}
\usepackage{fontspec}
\usepackage{unicode-math}
\usepackage[super,comma,sort&compress]{natbib}
\usepackage{xcolor}
\usepackage{fancyhdr}
\usepackage{titlesec}
\usepackage{needspace}
\definecolor{refblue}{HTML}{194C73}
\definecolor{runningink}{HTML}{525D65}
\usepackage[unicode,pdfversion=1.7,colorlinks=true,linkcolor=black,citecolor=refblue,urlcolor=black,
    bookmarksopen=true,bookmarksnumbered=false,pdfdisplaydoctitle=true]{hyperref}
\hypersetup{
  pdftitle={Discovering explicit mechanics formulations with agentic AI},
  pdfauthor={Chang Sun, Zhaoyang Hu, Daijun Hu, Hou Yi Chia, Wentao Yan},
  pdfsubject={Preprint},
  pdfkeywords={agentic AI, explicit formulations, mechanics, model discovery}
}
\titleformat{\section}{\fontsize{15}{17.5}\selectfont\bfseries\raggedright}{}{0pt}{}
\titleformat{\subsection}{\fontsize{12}{14.1}\selectfont\bfseries\raggedright}{}{0pt}{}
\titlespacing*{\section}{0pt}{12pt plus 2pt minus 2pt}{3pt}
\titlespacing*{\subsection}{0pt}{6.5pt plus 2pt minus 1pt}{2pt}
\newcommand{\SectionSpace}{\Needspace{10\baselineskip}}
\newcommand{\SubsectionSpace}{\Needspace{5\baselineskip}}
\newcommand{\CaptionStyle}{\fontsize{9.5}{11.15}\selectfont}
\renewcommand{\figurename}{Fig.}

\makeatletter
\long\def\@makecaption#1#2{%
  \vskip 5.5pt%
  \begingroup\CaptionStyle%
  \hyphenpenalty=3000%
  \leftskip=0pt \rightskip=0pt \parfillskip=0pt plus 1fil%
  \setlength{\parskip}{0pt}%
  \noindent\textbf{#1 \textbar{}}\space#2\par%
  \endgroup}
\makeatother
\newcommand{\ModelLink}[1]{\hyperlink{table#1}{\textcolor{refblue}{#1}}}
\newcommand{\ModelTable}[1]{Extended Data Table~\ModelLink{#1}}
\newcommand{\ModelTables}{Extended Data Tables~\mbox{\ModelLink{1}–\ModelLink{3}}}
\newcommand{\ModelAndBenchmarkTables}{Extended Data Tables~\mbox{\ModelLink{1}–\ModelLink{4}}}
\newcommand{\BenchmarkLink}{\ModelLink{4}}
\newcommand{\ActivityFigure}{Extended Data Fig.~\hyperlink{activityfigure}{\textcolor{refblue}{1}}}

\title{Discovering explicit mechanics\\formulations with agentic AI}
\author{Chang Sun\textsuperscript{a}, Zhaoyang Hu\textsuperscript{a},
  Daijun Hu\textsuperscript{b}, Hou Yi Chia\textsuperscript{a},
  Wentao Yan\textsuperscript{a,*}}
\date{}
\makeatletter
\renewcommand{\maketitle}{%
  {\fontsize{23}{26}\selectfont\bfseries\@title\par}%
  \vspace{13pt}%
  {\fontsize{14}{16}\selectfont\@author\par}%
}
\makeatother
\renewenvironment{abstract}
  {\vspace{21pt}\hrule height 0.45pt\vspace{13pt}%
   \pdfbookmark[1]{Abstract}{abstract}%
   {\fontsize{15}{18}\selectfont\bfseries Abstract\par}
   \hyphenpenalty=10000\fontsize{12}{16}\selectfont}
  {\par\vspace{14pt}\hrule height 0.45pt}

\begin{document}
\thispagestyle{plain}
\vspace*{0.12\textheight}
\begin{center}
  \maketitle
  \vspace{5pt}
  {\fontsize{10.7}{13}\selectfont
  \textsuperscript{a}Department of Mechanical Engineering, National University of Singapore,\\
  Singapore, 117575, Singapore\par
  \textsuperscript{b}Department of Mechanical Engineering, Imperial College London, UK\par
  \textsuperscript{*}Corresponding author: Wentao Yan, e-mail: \href{mailto:mpeyanw@nus.edu.sg}{\textcolor{refblue}{mpeyanw@nus.edu.sg}}.\par}
\end{center}

\begin{abstract}
Discovering explicit formulations in mechanics requires determining which physical mechanisms govern a
response and how to represent their interactions mathematically. This work investigates whether
artificial intelligence (AI) agents can undertake these scientific tasks across eight diverse mechanics
problems through a common process of inquiry. Drawing on established domain knowledge and high-fidelity
numerical evidence, the agents autonomously conduct controlled numerical experiments to diagnose
omitted mechanisms, derive distinct mathematical formulations ranging from analytical relations to
coupled boundary-value problems and state-evolution laws, and delineate their limits of validity. The
resulting explicit formulations substantially outperform classical approximations, rival or surpass
recent specialized methods and approach or match the accuracy of simulation-based methods across
multiple regimes. These findings suggest that the process of model discovery itself can generalize
across diverse physical regimes, revealing the potential of agentic AI to transform computational
science from solving prescribed problems to constructing reusable scientific knowledge.
\end{abstract}

\clearpage
\setlength{\abovedisplayskip}{5.0pt plus 1pt minus 1pt}
\setlength{\belowdisplayskip}{5.0pt plus 1pt minus 1pt}
\setlength{\abovedisplayshortskip}{4pt}
\setlength{\belowdisplayshortskip}{5.0pt}
\pdfbookmark[1]{Introduction}{introduction}
\noindent
Discovering mathematical formulations that explain and predict physical behavior lies at the heart of
science and engineering. Across computational and mechanical engineering, explicit governing equations and
analytical models distill complex physical phenomena into inspectable, transferable knowledge, enabling
both physical interpretation and quantitative analysis across diverse conditions. However, realistic
engineering systems frequently introduce coupled geometric, material and boundary behaviors that exceed
the assumptions of established analytical models.\cite{Chen2017Fracture,Yan2021Shell,Yu1990,Freund2000} Under
varying loads, geometries and boundary restraints, the resulting predictive discrepancies not only
identify where existing formulations hold or fail, but also quantify how severely and systematically their
predictions deviate. Despite this, observed discrepancies do not prescribe how new or revised mathematical
descriptions should be constructed. Deriving explicit, problem-tailored mathematical formulations from
established physical knowledge and quantitative discrepancies thus remains a central challenge.

Conventional model development relies on manual analytical derivation, asymptotic approximation and
problem-specific modeling guided by specialized domain intuition. Although this traditional workflow
delivers mechanistic depth across physical analysis, mathematical derivation and limits of validity, every
model must be constructed anew for each physical regime, preventing conventional mechanics from offering a
unified operational paradigm across problem classes. Machine learning achieves the opposite strength by
establishing unified, transferable pipelines spanning data collection, training and evaluation across
disparate domains. Symbolic and sparse regression methods seek explicit equations from data or weak-form
physical constraints.\cite{Brunton2016,Flaschel2021,Ruan2026} In parallel, data-driven neural surrogates
and neural operators enable rapid prediction by mapping operating conditions directly to mechanical
responses,\cite{Mianroodi2021,Lu2021,Yin2024} while physics-informed and hybrid machine learning
approaches embed governing laws or physical constraints into neural networks to enhance physical
consistency and data efficiency.\cite{Raissi2019,Karniadakis2021} However, both data-driven and
physics-informed neural approaches either presuppose predefined governing equations or leave learned
corrections embedded within network weights, returning numerical outputs while keeping the underlying
physical description implicit. By contrast, existing equation discovery methods typically search over
predefined function libraries or fixed symbolic spaces, limiting their flexibility to derive coupled
boundary-value formulations or history-dependent state laws for complex engineering systems. Consequently,
traditional mechanics excels at mechanistic depth within individual regimes while machine learning excels
at cross-domain prediction, leaving the systematic discovery of explicit, coupled mathematical
formulations across diverse physical structures an open scientific challenge.

Large language models (LLMs) open a fundamentally different pathway by enabling AI systems to construct
explicit mathematical formulations directly. Drawing on broad scientific knowledge, LLMs can identify
relevant physical principles, interpret how quantitative discrepancies evolve across operating conditions
and refine interpretable mathematical relationships through numerical
feedback.\cite{Guo2025,Naegele2026,RomeraParedes2024} End-to-end autonomous AI research agents have also
begun automating ideation, experimentation and manuscript drafting in machine learning and chemical
research, although open-ended autonomy still faces persistent bottlenecks in methodological rigor and
reliable verification relative to domain standards.\cite{Lu2026Scientist,Boiko2023} Within computational mechanics, early LLM frameworks focused primarily on automating finite-element
modeling and solver execution,\cite{Ni2024,Deotale2026} accelerating predefined simulations while
leaving their underlying physical descriptions unchanged. More recent efforts have extended LLM-based
reasoning to constitutive law discovery and physics-constrained constitutive
modeling.\cite{Ma2024SGA,Tacke2026} Even with these advances, existing automated frameworks rarely
adapt case by case across the full mechanics modeling cycle, from controlled mechanism diagnosis and
competing-effect analysis to diverse mathematical derivations and explicit verification of limits of
validity. Whether AI agents can undertake the scientific reasoning required to diagnose omitted
physical mechanisms, derive explicit mathematical formulations and establish their limits of validity
across fundamentally different mechanics problems remains an open question.

This study conducts an empirical investigation into the capacity of agentic AI to perform scientific
inquiry and explicit model discovery in computational mechanics. Through a shared inquiry process
supported by a multi-role agentic AI system, agents combine established domain knowledge with
high-fidelity numerical evidence to autonomously diagnose omitted physical mechanisms, derive
problem-specific mathematical formulations solely from accessible engineering inputs and delineate
explicit limits of validity. To test this capacity across fundamentally different physical and
mathematical structures, the investigation spans eight diverse mechanics problems encompassing material
and geometric nonlinearity, unilateral interfacial contact, thermomechanical and fluid-structure
coupling, transient transport, structural instability and path-dependent fracture mechanics. Across
these disparate governing equations, the agents construct distinct mathematical representations
spanning analytical relations, nonlocal closures, coupled boundary-value solvers and state-evolution
laws, together with their underlying physical assumptions and derivations. On matched benchmarks, the
resulting formulations substantially outperform classical approximations, rival or surpass recent
specialized methods and approach or match the accuracy of simulation-based methods across multiple
regimes, offering empirical evidence for cross-regime generalizability of the discovery process itself.

\SectionSpace
\section{Results}

\subsection{Agentic discovery of explicit mechanics formulations}

\begin{figure}[!t]
    \centering
    \includegraphics[width=158mm]{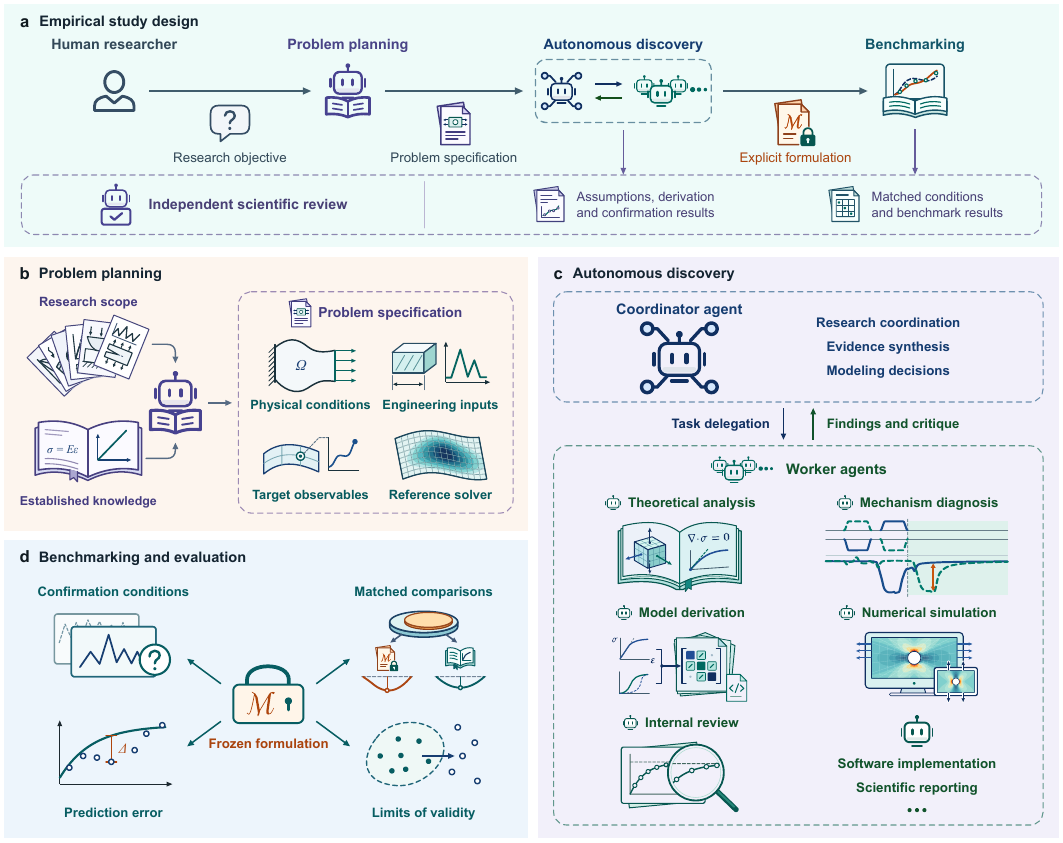}\par
    \hypersetup{pdfview=Fit}\pdfbookmark[2]{Fig. 1 | Empirical study design}{paperfig1}%
    \caption[Empirical study design for agentic discovery]{\textbf{Empirical study design for agentic discovery of explicit mechanics formulations.}
\textbf{a,}~A human researcher defines the mechanics domain, overall scientific objective, study scope
and key milestones. Planning agents formalize the research problem, and the autonomous discovery team
constructs an explicit formulation.
\textbf{b,} Drawing on established domain knowledge, planning agents specify the physical
conditions, accessible engineering inputs, target observables, the high-fidelity reference problem and verification criteria.
\textbf{c,} Within the autonomous discovery team, the coordinator agent dynamically assigns tasks to
worker agents, integrates theoretical and numerical evidence and makes modeling decisions. Worker
agents contribute their findings and critiques throughout the investigation.
\textbf{d,}~The frozen formulation is evaluated on confirmation configurations with withheld reference
responses to quantify prediction errors and benchmarked against existing methods under matched
conditions.}\label{fig:design}
  \end{figure}

To investigate agentic model discovery under consistent experimental conditions, a human researcher
defines the mechanics domain, overall scientific objective, study scope, computational resources and key
milestones, initiating a multi-role workflow organized into problem planning, autonomous discovery and
independent scientific review (Fig.~\ref{fig:design}a). Planning agents draw on established domain
literature to formalize each concrete mechanics problem, specifying its governing physical laws,
boundary conditions, accessible engineering inputs, target observables, the high-fidelity reference
problem and verification criteria, and diagnostic versus confirmation regimes (Fig.~\ref{fig:design}b).
Depending on the task, these specifications may also supply discriminating diagnostic controls,
candidate physical hypotheses or parsimony limits on auxiliary states while leaving final closure
choices, internal state definitions and mathematical derivations to the discovery team. Autonomous
discovery then operates inside a local scientific computing environment through a coordinator-worker
loop, executing tens of thousands of tool calls across the eight investigations from initial task
deployment through post-lock checks (\ActivityFigure{}). Within this loop, a coordinator agent organizes
the inquiry, integrates evidence and makes modeling decisions, delegating derivations, simulations,
solver implementation and internal checks to worker agents while selectively escalating demanding
theoretical steps back to coordinator-level reasoning. Once the autonomous discovery group delivers a
finalized model, an independent reviewing group interfacing with the human researcher assesses
scientific completeness, physical assumptions and confirmation evidence, ensuring that the formulation
remains fixed before downstream benchmarking. Each completed investigation delivers an explicit
mathematical formulation, accompanied by its physical assumptions and mathematical derivation, that
predicts target responses on new configurations directly from the accessible inputs.

Inside the coordinator-worker loop, theoretical analysis and numerical experimentation proceed iteratively
according to the demands of each mechanics problem (Fig.~\ref{fig:design}c). Drawing on established domain
knowledge, including conservation laws, constitutive theory, scaling relations and existing analytical
approximations, agents characterize systematic discrepancies against verified high-fidelity references. To
diagnose the origin of those discrepancies, they inspect full-field reference responses and conduct
controlled numerical interventions, such as selectively suppressing deformation modes or varying boundary
restraints, to isolate dominant physical drivers. From these findings, they express the controlling
mechanisms through governing equilibrium, compatibility, conservation and boundary relations solely in
terms of accessible engineering inputs, allowing the underlying physics to determine the mathematical
form. Throughout the loop, internal physical verification examines dimensional consistency, limiting
behavior and structured residual patterns, directing further interventions, revision of physical
assumptions, refinement of secondary corrections or introduction of evolving state variables.

\Needspace{6\baselineskip}
This study design separates shared research conditions from autonomous scientific
decisions. Across all eight problems, the multi-role organization, verification structure and iterative
coupling of theoretical analysis with numerical experimentation are held common, whereas modeling
decisions, additional interventions, mathematical forms, state representations and validity analyses are
executed autonomously according to the governing physics of each problem. Downstream of model discovery,
each finalized formulation is benchmarked independently on matched problems against established
approximations, recent specialized methods and simulation-based methods, and evaluated beyond its
explicit premises to delineate practical limits of validity (Fig.~\ref{fig:design}d). The next section
surveys quantitative benchmark performance across all eight diverse mechanics cases, while the
subsequent four sections examine representative trajectories spanning information-sufficiency diagnosis,
consistent coupling of competing effects, history-dependent state evolution and cross-regime transfer
with explicit physical limits. Exact model assignments, multi-role organization and verification
procedures are detailed in Methods.

\SubsectionSpace
\subsection{Discovered formulations rival specialized methods across eight mechanics cases}

To test whether the inquiry process outlined in Fig.~\ref{fig:design} generalizes across disparate
governing equations, it was applied separately to eight diverse mechanics cases covering path-dependent
plasticity, interfacial elastic contact, restrained welding, nonlinear wafer warpage, finite-domain heat
conduction, supply-limited elastohydrodynamic lubrication (EHL), imperfection-sensitive shell buckling
and overload fatigue crack growth. Guided by the governing physics, the agents constructed a distinct
mathematical form for each case (\ModelTables{}). Benchmarking against classical approximations tests whether
the agents identify and overcome existing theoretical limitations, cutting errors by roughly one to more
than four orders of magnitude across all eight regimes.

\begin{figure}[!p]
  \centering
  \begin{minipage}{158mm}\setlength{\parskip}{0pt}%
    \centering
    \includegraphics[width=158mm]{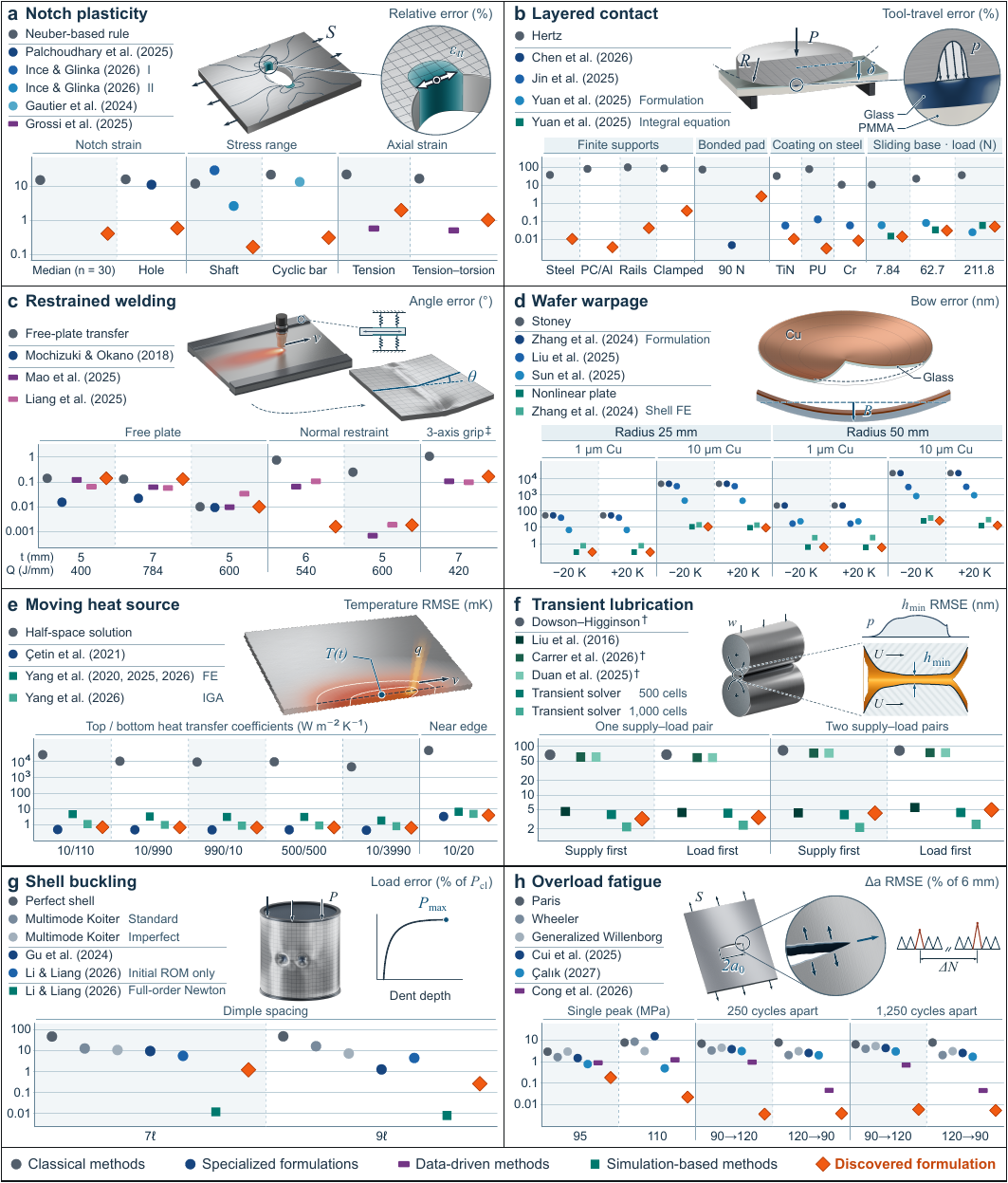}\par
    \renewcommand{\CaptionStyle}{\fontsize{8.55}{10.05}\selectfont}%
    \hypersetup{pdfview=Fit}%
    \pdfbookmark[2]{Fig. 2 | Prediction errors across eight mechanics problems}{paperfig2}%
    \caption[Prediction errors across eight mechanics problems.]{\textbf{Prediction errors across eight mechanics problems.} All errors are evaluated against converged
high-fidelity reference solutions on logarithmic scales and plotted left to right in key order within
each condition. Symbols distinguish classical approximations (gray circles), specialized formulations
(blue circles), data-driven methods (purple squares), competing simulation-based methods (teal squares)
and the frozen discovered formulations (orange diamonds); full values are listed in Extended Data
Table~\BenchmarkLink{}.
\textbf{a,} Notch plasticity.
\textbf{b,} Layered contact; the four finite-support configurations show maximum absolute relative
tool-travel error across three applied loads.
\textbf{c,}~Restrained welding; the double dagger (\textdaggerdbl{}) marks T6, the three-axis grip
outside the calibration range of the restraint correction.
\textbf{d,} Wafer warpage; Stoney\cite{Stoney1909} and the formulas of Zhang et al.\cite{Zhang2024} and
Liu et al.\cite{Liu2025} are extrapolated on 10~µm Cu, whereas Sun et al.\cite{Sun2025} is extrapolated
only at 50~mm radius with 10~µm Cu (±20~K).
\textbf{e,} Moving heat source; reference numerical uncertainty precludes ranking among finite-plate
methods.
\textbf{f,} Transient starved lubrication; daggers mark extrapolation.
Dowson–Higginson\cite{Marian2023} assumes steady full flooding. The adapted Liu et al.\cite{Liu2016}
solver conserves mass (1,025 nodes, step \(0.10\,T_0\)), whereas adapted Carrer et al.\cite{Carrer2026}
and Duan et al.\cite{Duan2025} implementations share a fully flooded transient solver lacking
independent inlet supply disturbances; no explicit formulation capturing both time-varying load and
supply disturbances was found in the surveyed literature.
\textbf{g,} Shell buckling; the initial reduced-order model (ROM) of Li and Liang\cite{Li2026} predicts
bifurcation, whereas the reference and discovered formulation identify a limit point.
\textbf{h,}~Overload fatigue; Cong et~al.\cite{Cong2026} reports medians across the three primary
5,000-step runs, none of which met the nominal stopping criterion (seed 2 met it when extended to 15,000
steps). Comparator details appear in Supplementary Information.}\label{fig:benchmarks}
  \end{minipage}
  \end{figure}

Direct benchmarks under matched physical definitions span three complementary comparator classes,
evaluating the frozen formulations against classical analytical approximations, recent specialized or
data-driven methods and simulation-based methods that rely on spatial discretization or full-order
numerical correction (Fig.~\ref{fig:benchmarks}). Evaluating explicit formulations alongside
simulation-based methods sets a demanding bar beyond analytical baselines, measuring how closely
theory-derived expressions preserve the predictive fidelity of numerical simulation for target
observables. In notch plasticity, the structural closures hold constraint-sensitive notch-root strain
and stress errors below 2\%, versus 2.6\% to 29.6\% for redistribution, plastic-corrector and
localization-operator methods\cite{Ince2026,Palchoudhary2025,Gautier2024} (\ModelTable{4}a). In wafer
warpage, the meshless solver cuts high-stress silicon-nitride curvature errors to approximately 0.01\%
against 17.4\% to 18.6\% for an empirical master curve,\cite{Gu2026} and keeps copper-on-glass bow
errors within 0.026~µm to match nonlinear plate and shell finite elements\cite{Zhang2024} where
thin-film relations deviate by up to several micrometers on thicker coatings.\cite{Liu2025} In
restrained welding under sliding hold-down restraint, the strip-ratio correction uses only
unclamped-coupon calibration to surpass neural-network\cite{Mao2025} and restraint-matched
database\cite{Liang2025} methods on T3 while remaining indistinguishable from them within reference
uncertainty on T4; under three-axis gripping outside its calibration regime (T6), its error is
0.1649\(^{\circ}\), compared with 0.1064\(^{\circ}\) and 0.09749\(^{\circ}\) for the two comparators
(\ModelTable{4}c). In transient EHL, the inventory-transport law keeps minimum-film trace errors between
3.23 and 4.95~nm across four starved histories, versus 66.7 to 82.2~nm for steady literature
formulas\cite{Marian2023} and 7.71 to 21.71~nm for a fitted lag baseline, matching the trace accuracy of
a similar-cost 500-cell transient solver while holding recovery-time bias within 0.04 transit times and
outperforming both 500-cell and 1,000-cell transient solvers on film recovery timing (\ModelTable{4}f).
In shell buckling, the softening-corrected law holds load errors on two double-dimple cylinders to
\ensuremath{-}0.012 and \ensuremath{-}0.003 of the classical load and identifies both limit-point
instabilities, outperforming multimode Koiter theory and stiffness-reduction
transfer.\cite{Li2026,Gu2024} In overload fatigue, the three-state wake law keeps trajectory errors
across six histories between 0.0036\% and 0.178\% of the 6~mm extension, improving upon plastic-zone,
single-overload and neural-network models\cite{Cui2025,Calik2027,Cong2026} alongside a generic
three-state empirical baseline (\ModelTable{4}h and Supplementary Table~10.10). It also captures the
direction and magnitude of paired sequence contrasts across two independent strip-yield references
(73.52 and 110.47~µm versus 73.53 and 110.94~µm in the primary reference and 74.49 and 113.53~µm in the
independent implementation), achieving submicrometer agreement with the primary reference even though
the 0.476~µm F5/F6 deviation exceeds the 0.3164~µm grid-change indicator.

Where simulation-based methods, established numerical solvers or pretrained neural operators already
capture the governing physics, the derived formulations achieve comparable accuracy. The layered
contact solver matches load-depth responses of multilayer propagator\cite{Jin2025} and supported-layer
integral-equation\cite{Yuan2025} implementations to approximately 0.03\% and 0.001\%, respectively. The
finite-plate thermal model recovers the exact linear Green function solution consistent with
semi-analytical and hybrid finite-domain implementations.\cite{Cetin2021,Yang2020,Yang2026} Likewise,
the incremental notch closure matches the pretrained neural operator NeuberNet\cite{Grossi2025} on
shared monotonic benchmarks using solely linear elastic influence operators and the material
constitutive law. Notably, several benchmark regimes combine multiple coupled mechanisms, including
finite supports, thick-film geometric nonlinearity and simultaneous load and supply disturbances, that
exceed the scope of explicit analytical formulations identified in the surveyed literature, leaving
recent comparators to be evaluated under adaptation or extrapolation (Fig.~\ref{fig:benchmarks} and
Extended Data Table~\BenchmarkLink{}).

\clearpage
  \clearpage

Together, these benchmarks confirm that agentic model discovery can deliver explicit formulations
rivaling or surpassing recent peer-reviewed methods across disparate physics, with prediction errors
compiled in Extended Data Table~\BenchmarkLink{} and computational profiles in Supplementary Notes~3–10.
Because summary accuracy alone cannot show how physical insight shapes explicit mathematical structure,
the following sections dissect four core aspects of model discovery across representative cases, pairing
four enlarged research episodes from the full activity records (Fig.~\ref{fig:episodes} and
\ActivityFigure{}) with their underlying mechanics across information-sufficiency diagnosis, consistent
coupling of competing effects, state evolution and limits of validity.

\SubsectionSpace
\subsection{Controlled interventions uncover omitted spatial and process physics}

When established analytical relations lose fidelity, model discovery begins by testing whether retained
inputs carry sufficient physical information to govern the target response. In the notch elastoplasticity
case, classical Neuber rules map local elastic root stresses directly to elastic-plastic root strain.
Grounding the diagnosis in small-strain continuum equilibrium, the agent expressed root strain as the
elastic load response plus the nonlocal linear influence of surrounding plastic strains (\ModelTable{1}). Purely
elastic evaluation predicted a sign reversal in small-plasticity Neuber error near a hardening exponent of
0.452 in a U-notch, confirmed numerically between 0.4 and 0.5. However, compact scalar restraint closures
broke down once yielding expanded. The agent then performed controlled interventions holding the local
elastic root history and root constitutive law identical while varying only the permitted yielding radius.
Final root strain still shifted 2.2-fold in a circular hole and 1.6-fold in a U-notch. Through this
intervention, the agent discovered that identical local inputs cannot uniquely determine the response once
plasticity spreads.

Translating this discovery into explicit form, the agent replaced scalar rules with a parameter-free
shell-wise structural closure (SSC) resolving surrounding plastic strains across elastic von Mises
iso-stress shells and root-distance bins via the continuum influence operator. Progressive structural
comparisons on monotonic confirmation cases showed that resolving radial distance and unconstrained
plastic flow directions drove the main gains, removing bias and reducing median root-strain error from
15.25\% under Neuber theory to 0.41\%, with a worst error of 2.06\%.

\begin{figure}[!p]
    \centering
    \noindent\makebox[\linewidth][c]{%
      \begin{minipage}{180mm}
        \setlength{\parskip}{0pt}%
        \centering
        \includegraphics[width=\linewidth]{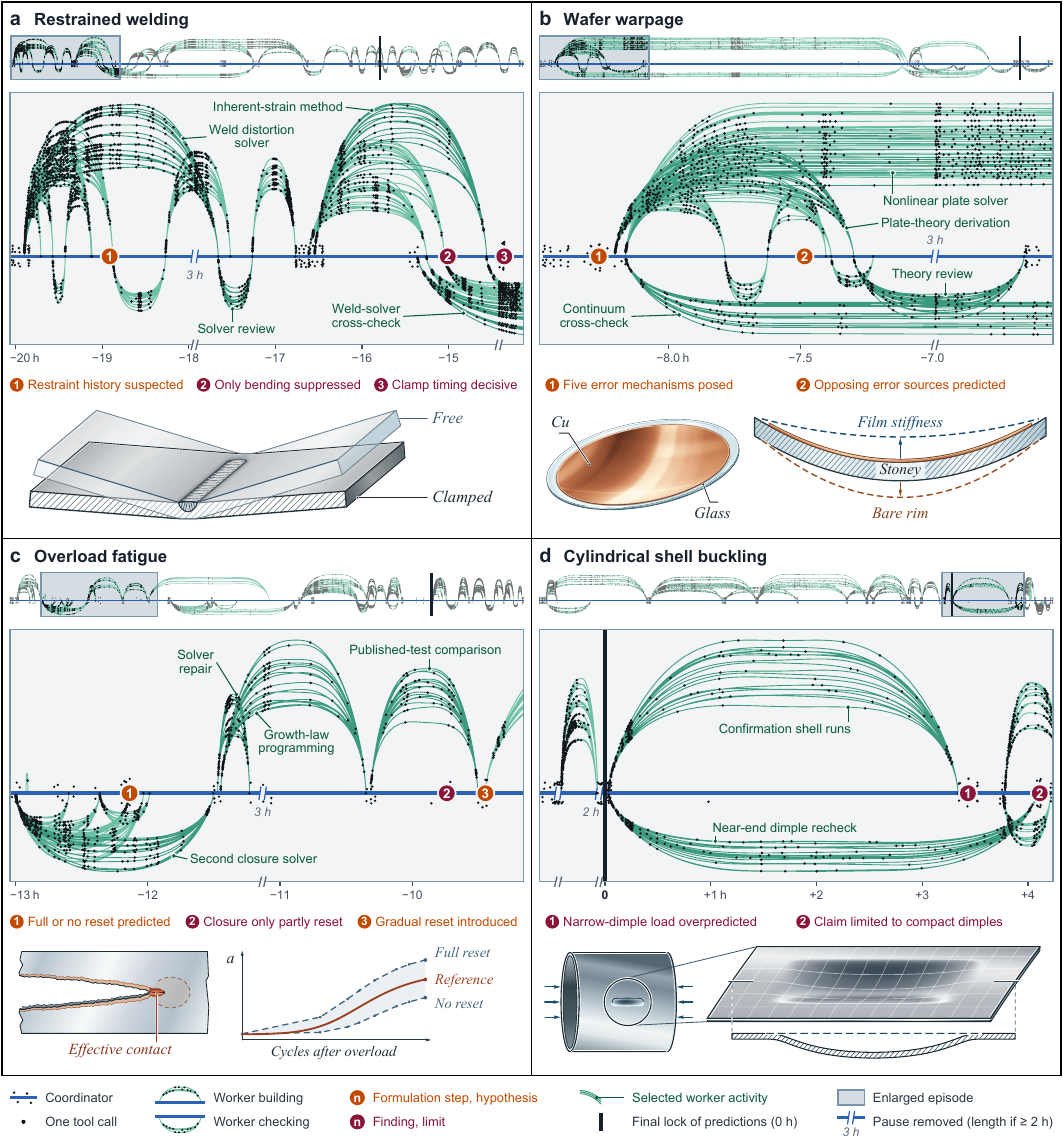}\par
        \renewcommand{\CaptionStyle}{\fontsize{9.15}{10.85}\selectfont}%
        \hypersetup{pdfview=Fit}%
        \pdfbookmark[2]{Fig. 3 | Recorded research episodes in four mechanics problems}{paperfig3}%
        \caption[Recorded research episodes in four mechanics problems.]{\textbf{Recorded research episodes in four mechanics problems.}
Panels \textbf{a–d} show, in order, the investigations in rows \mbox{\textbf{c}, \textbf{d}, \textbf{h} and \textbf{g}} of \ActivityFigure{}.
Each overview highlights the interval enlarged below it. Time is measured in hours relative to the
final prediction lock (0~h). Scales vary by panel. Double strokes mark omitted pauses.
Green bundles above and below the blue coordinator line show workers building and checking models,
respectively. Black dots mark tool calls. Numbered markers identify hypotheses or formulation
steps (orange) and findings or limits (dark red).
\textbf{a,}~The plate held down throughout welding and cooling (solid) showed less angular distortion
after release than the plate left unclamped (free) throughout (translucent). Flank slopes are
magnified 36-fold.
\textbf{b,}~Relative to the area-averaged Stoney estimate, accounting for film stiffness
reduces the magnitude of downward bow, whereas resolving the bare rim increases it.
The two changes are shown separately at threefold magnification.
\textbf{c,}~A second equal overload only partly reset crack-face contact. Dashed curves show
the predicted crack half-length \(a\) for full and zero reset. The solid curve shows the
strip-yield reference. Cycles since the second overload are plotted on a logarithmic scale.
\textbf{d,}~The model overpredicted the buckling load for an axially elongated, narrow initial dimple
four times as long as it was wide. The axial section passes through its deepest point. The dashed line
marks the perfect cylinder. Dimple depth and wall thickness are exaggerated.}\label{fig:episodes}
      \end{minipage}%
    }\par
  \end{figure}

A related form of input insufficiency arises in the restrained welding distortion case, where
conventional inherent-strain transfer applies unclamped-coupon plastic strains directly to clamped
plates and omits fixture effects during heating and cooling. Holding the weld thermal history fixed, the
agent executed controlled clamping interventions across paired clamped and unclamped plates
(Fig.~\ref{fig:episodes}a). On the diagnostic plate pair S4c/S4, hold-down restraint selectively
suppressed bending inherent deformation to a ratio of 0.172 while leaving shrinkage nearly unchanged at
0.997, ruling out uniform rescaling. After an initial absolute strip closure failed to recover
three-dimensional weld angles, the agent encoded this mode separation into an explicit ratio law
multiplying unclamped-plate predictions by the clamped-to-unclamped strip angle ratio, calibrated solely
on unclamped coupons (\ModelTable{1}). On the confirmation plates T3 and T4, where the corresponding
bending ratios were 0.119 and 0.041 while shrinkage remained 0.999, angular distortion errors dropped
from +0.756 and +0.248~degrees to +0.0016 and +0.0018~degrees.

In both cases, controlled numerical interventions uncovered why compressed local or unclamped inputs fail
to uniquely determine the mechanical response, enabling the agent to derive explicit formulations that
incorporate the missing spatial or process physics.

  \clearpage

\SubsectionSpace
\subsection{Targeted comparisons guide consistent physical coupling under competing effects}

When multiple mechanisms interact and partially offset one another, model discovery must determine which
interacting effects to couple and which secondary corrections are physically consistent with the continuum
response. In the wafer warpage case, area-averaged Stoney estimates exhibit large bow errors reversing
sign across coated geometries. Independently varying film thickness, coverage fraction and cooling load on
diagnostic wafers, the agent discovered that finite film stiffness and partial coverage push Stoney errors
in opposite directions (Fig.~\ref{fig:episodes}b), whereas geometric nonlinearity introduces membrane-bending stiffening at larger
deflections. Because thickness and coverage errors partially cancel in the classical estimate, correcting
partial coverage alone with a thin-film solution worsened diagnostic bow error on a thick, partially
coated wafer from \ensuremath{-}12.8~µm to \ensuremath{-}31.3~µm.

Guided by these findings, the agent coupled finite-thickness laminate elasticity, two-region continuity
and axisymmetric von Kármán nonlinearity into a meshless Chebyshev-collocation plate solver, with a
complex-potential extension for eccentric patches (\ModelTable{2}). Equally important, the agent tested
analytical edge-transfer corrections against diagnostic references. Whereas the stress edge deficit
improved film-stress predictions, the analytical bow edge term reached 1.1 to 3.6 times the residual bow
discrepancy between linear laminated plate and continuum solutions. The agent therefore retained the
stress correction and omitted the inconsistent bow term on the basis of residual consistency. Across
three confirmation wafers, the finalized formulation compressed Stoney bow errors of 13.7 to 33.9~µm and
linear plate errors of 2.5 to 10.5~µm to at most 0.032~µm, while lowering mean film-stress errors of 3.9
to 6.4~MPa to at most 0.008~MPa.

Targeted comparisons also guided consistent coupling of interacting boundary and structural mechanics in
the supported layered elastic contact case. An initial formulation replaced half-space Hertz compliance
with layered-stack and plate compliance on idealized line supports, assuming top-face long-wave transfer
on the bottom face. However, when unsymmetric laminates rest on finite-width rigid supports, unilateral
bottom-face contact interacts directly with distinct top-to-bottom bending transfer from
through-thickness deformation. After formulating both unilateral bottom-support contact and reciprocal
bottom-face laminate compliance inside a unified two-contact boundary-value solver (LSC-R;
\ModelTable{2}), the agent conducted factorial comparisons on diagnostic laminates to evaluate the two
revisions separately and jointly, confirming that adding unilateral bottom-support contact alone leaves
substantial errors. On a fresh unsymmetric laminate resting on an annular support, bottom-support
contact alone degraded line-support predictions, raising tool-displacement error from 0.18\% to 0.33\%
and local-indentation error from 0.46\% to 1.93\%, whereas the coupled solver cut both to below 0.01\%
and approximately 0.02\%. Across four confirmation configurations, it keeps tool-displacement errors
within 0.4\% on axisymmetric disks and roughly 1\% in three dimensions, with local-indentation errors at
most 0.84\%.

Together, the wafer warpage and layered contact cases show how targeted diagnostic comparisons expose
error cancellation, identify physically consistent secondary corrections and establish mutually consistent
couplings.

\SubsectionSpace
\subsection{Mechanistic diagnostics identify evolving states for history-dependent mechanics}

When mechanical response depends on prior loading or supply history, formulations driven solely by
instantaneous inputs cannot distinguish histories that leave different internal states. Across three
history-dependent cases, mechanistic diagnostics enabled the agent to uncover distinct physical memory
carriers and match each formulation to how history is stored. In the transient supply-limited EHL case, a
memoryless quasi-steady starved map predicts film recovery 15.5 transit times early after a
supply-depletion pulse. Diagnosing reference fields, the agent discovered that memory arises from
rolling-speed contact convection, moving-edge entrainment during load ramps and mass conservation of
excess liquid stored in the strongly nonlinear inlet wedge. Expressing this balance in explicit form, the
agent coupled a scalar excess-liquid inventory closed by steady supplied-layer solutions to contact
transport and two moving-edge variables, while rejecting a meniscus-position state that delayed recovery
(\ModelTable{3}). Across four confirmation histories, this formulation cuts mean normalized minimum-film-thickness
trace error from 0.278 under the quasi-steady map and 0.072 under a fitted lag baseline to 0.021. Its
recovery times match the extrapolated reference within 0.07 transit times inside reference uncertainty,
whereas the lag baseline and a 500-cell solver recover 4.5 to 5.7 and 1.3 to 1.5 transit times early. On
reversed pulse sequences, it captures 98\% of the squared common-input tail difference, versus 64\% for
pure delay and 89\% for the lag baseline, while removing inlet storage or transport inflates mean error
5.4-fold to 0.115 and 4.2-fold to 0.089.

In the overload fatigue crack-growth case, memoryless laws such as Paris or Walker rules show zero
sequence sensitivity and established one-state models miss delayed post-overload retardation. Diagnosing
wake-contact fields in a strip-yield plate model, the agent discovered that a thickened plastic wake
forms a compressed contact wedge growing one-to-one with crack advance from a fixed trailing edge to an
overload-controlled cap before decaying across the overload plastic zone. Encoding this mechanism into
an event-driven law, the agent tracked three overload-updated states, namely the controlling overload
tip position, peak stress and wedge trailing edge, paired with a closed-form opening-stress relation and
a progressive lift-off update refined after sharp wake resets failed on repeated equal overloads
(Fig.~\ref{fig:episodes}c and \ModelTable{3}). Across four confirmation histories, this wake law cuts
mean normalized crack-extension error from 7.01\% under a calibrated Paris law and 1.44\% to 3.80\%
under the selected calibrated one-state models (compared with 4.24\% for original Willenborg and 55.06\%
for fixed-parameter Patankar–Ray; Supplementary Table~10.7) to 0.0033\%, or roughly 0.20~µm, reproducing
paired sequence-reversal contrasts of 49.74 and 121.8~µm at 49.72 and 121.6~µm. Removing the three
states inflates error to 7.81\%, while a generic three-state empirical baseline still leaves 0.347\%
error with large contrast deviations, confirming that physical memory structure drives accuracy.

Finally, in the cyclic and three-dimensional notch elastoplasticity case, compact inlet or event
variables prove insufficient because memory is spatially distributed. Extending continuum equilibrium to
cyclic loading, the agent discovered that the elastic influence operator carries no memory, leaving
prior loading encoded in constitutive internal variables across the surrounding plastic zone
(\ModelTable{3}). Whereas local incremental rules distort evolving multiaxial restraint and
per-component energy closures lose convergence on non-proportional paths, the agent constructed an
incremental structural closure (ISC) evolving full \(J_{2}\) elastoplastic states across nested elastic
cells before closing root tensors via the influence operator. Across fresh plane-strain, axisymmetric
and three-dimensional confirmation configurations, ISC lowers family-median last-cycle range errors to
0.05\% to 0.23\%, versus 2.1\% to 15.9\% for incremental Neuber rules and 1.8\% to 7.2\% across solvable
paths for incremental strain energy density. Collapsing the distributed cells into two cells degrades
spatial basis resolution (while retaining individual material histories at active integration points)
and inflates errors roughly tenfold to 0.8\% to 2.6\%, demonstrating the importance of spatial
resolution without ruling out all possible low-dimensional restraint representations.

Together, these three cases show how mechanistic diagnostics identify where physical memory resides and
produce matching state-evolution laws spanning continuous inlet storage, event-driven wake states and
distributed constitutive fields.

\SubsectionSpace
\subsection{Cross-regime transfer and physical limits of the discovered formulations}

The discovered formulations transfer directly across new materials, geometries and boundary regimes. In
the wafer warpage case, the meshless nonlinear plate solver constructed on 100~mm copper-on-glass wafers
transfers unchanged to 300~mm silicon-nitride-coated glass and isotropic silicon wafers. Below
symmetry-breaking bifurcation, it tracks continuum reference fitted curvatures within approximately
0.012\%, whereas classical Stoney estimates deviate by up to 73.4\% and an empirical master curve
deviates by 17.4\% to 25.4\%. Likewise, in the finite-plate heat-conduction case, the agent advanced a
finite-boundary hypothesis prior to the first reference comparison and recovered the exact
three-dimensional Green function series with face-resolved convective kernels (\ModelTable{1}).
Post-lock confirmation across H1–H4 subsequently exposed half-space underpredictions of up to 161.11~K
among the 152 primary readouts and up to 179.99~K among all 386 readouts. Both maxima occurred in H3.
Applied unchanged across 19 finite-plate regimes, this recovered formulation agrees with semi-analytical
and hybrid implementations and reproduces the 41.3~K near-edge peak elevation. Moreover, three plates
sharing a total Biot number of 0.125 with different top-to-bottom cooling splits diverge by 10.1 to
12.3~K in multi-pass peak temperatures, exposing physical information lost by a lumped-loss
approximation.

Because each formulation rests on explicit mechanical premises, targeted validity-limit tests directly
reveal where those premises hold and where broader physics is required. In the layered elastic contact
case, the coupled solver relies on laterally infinite local compliance kernels and remains within 0.06\%
of reference displacements on large backed layers. However, centrally indenting a small bonded
cylindrical pad (CA9) drives errors from 0.5\% to 2.4\% across the three applied loads, compared with a
maximum of 0.00975\% for a finite-cylinder symplectic expansion\cite{Chen2026} (a separate near-edge
indentation test, CA8, probes lateral rim proximity directly). In the wafer warpage case, film stresses
above symmetry-breaking bifurcation on 300~mm wafers leave the axisymmetric von Kármán solver on the
unstable symmetric branch, requiring a stability check and two-dimensional nonlinear model. For an
eccentric patch, applying one concentric nonlinear factor preserves global bow while leaving a 0.25~µm
localized profile error versus 0.05~µm for nonlinear plate elements. In the dimpled-shell buckling case
(Fig.~\ref{fig:episodes}d and \ModelTable{2}), an axially elongated dimple produces an unsafe 0.090
overprediction of the classical load. Furthermore, reducing the spacing between two midspan dimples from
nine to seven bending lengths raises reference capacity by 0.0090 of the classical load, whereas the
discovered law predicts a slight decrease of 0.0005. By contrast, the Koiter–Newton solver with
full-order Newton correction\cite{Li2026} recovers the positive shift, showing that the tested reduced
formulations did not capture this fine spatial interaction while leaving open whether alternative
reduced-order methods could do so.

Process-mode and history assumptions establish comparable limits of validity across the remaining cases.
In the restrained welding case, triaxial gripping cuts transverse shrinkage by 28\% to 48\%, moving
outside hold-down bending suppression and leaving a 37\% angular underprediction. In the cyclic notch
elastoplasticity case, superposing steady torque onto cyclic tension triggers cumulative shear
ratcheting, where ISC holds axial strain and stress ranges within 0.4\% while overpredicting
shear-strain range by 28.47\%, shear-stress range by 4.13\% and accumulated shear strain by 23\%. In the
transient EHL case, localized short-duration film underpredictions up to roughly 16\% of the initial
minimum film thickness arise when sharp depletion fronts cross the contact or unloading edge speeds near
0.83 of the rolling speed exceed the moderate-ramp basis (reaching 35.00~nm on H2, or 25.97\% of the
contemporaneous reference film thickness). In the overload fatigue case, basing the three-state wake law
on a fixed baseline stress ratio of 0.1 means extending across varying stress ratios or experimental
alloy spectra requires recalibration beyond the fixed-baseline regime, while the partial lift-off branch
was exercised only during diagnostic testing.

Across all eight mechanics cases, these cross-regime transfers and validity-limit evaluations confirm that
agentic model discovery delivers inspectable, reusable formulations while making explicit where broader
mechanics must take over.

\SectionSpace
\section{Discussion}

Across eight diverse mechanics problems, this empirical investigation demonstrates that agentic AI can
execute substantive scientific inquiry and autonomous model discovery. The resulting explicit
formulations substantially outperform classical approximations, rival or surpass recent specialized
methods and approach or match the accuracy of simulation-based methods across multiple regimes. Behind
these quantitative results, recorded activity trajectories across tens of thousands of tool calls show
the agents moving beyond parameter tuning to make consequential modeling decisions autonomously from
task deployment through post-lock checks (Fig.~\ref{fig:episodes} and \ActivityFigure{}). Across the eight studies, those decisions span a spectrum of scientific contributions compiled in
\ModelTables{}, from recovering an exact classical solution in finite-plate heat conduction to
constructing distinctive closures relative to the surveyed literature. Notable examples include
coupling excess-storage steady inversion with contact transport in starved EHL and face-resolved
long-wave replacement in layered contact with two unilateral interfaces, alongside modeling turns such
as extracting a predictive restraint ratio from an inaccurate strip model in welding and condensing
plastic-wake history into an event-driven contact-length law in fatigue, with case-by-case relations
to prior theory in Supplementary Notes~3–10. Crucially, each
completed study delivers explicit equations accompanied by transparent physical assumptions,
mathematical derivations and verified limits of validity. Because those assumptions and derivations
remain open to scrutiny, researchers can audit individual terms, examine limiting regimes, revise
hypotheses and integrate the formulations into broader engineering analyses as cumulative scientific
knowledge.

Synthesizing the eight discovery trajectories reveals four recurring principles through which explicit
formulations emerge from agentic inquiry. First, established domain knowledge provides a structured
theoretical foundation from which controlled numerical interventions test information sufficiency and
expose when compressed inputs cannot uniquely determine the response. Second, structured discrepancies
across operating regimes act as diagnostic physical evidence, guiding consistent coupling of competing
effects and decisions on which secondary corrections to retain or omit. Third, mathematical
representations and internal memory carriers emerge directly from the controlling physics, including
recovering exact classical solutions when the continuum problem admits them. Fourth, because every
formulation rests on explicit mechanical premises, targeted evaluations beyond those premises link
accuracy breakdowns directly to specific violated assumptions.

Together, these findings clarify how generalizability operates across three distinct levels and point
toward a broader research paradigm in computational science. At the model level, transfer tests
demonstrate that the discovered formulations generalize across new materials, geometries and loading
histories within their premises, with the eight cases collectively spanning all three axes. At the
inquiry level, the eight cases provide empirical evidence for process-level generalizability, showing
that one shared discovery process adapts its mathematical structure across disparate governing
equations. Whereas fully autonomous end-to-end research agents have targeted machine learning workflows
while still facing methodological rigor and verification bottlenecks,\cite{Lu2026Scientist} grounding
agentic reasoning in continuum physics, controlled interventions and quantitative verification
demonstrates a concrete route to research-grade model construction. Whether this process-level paradigm
transfers with comparable fidelity beyond continuum mechanics remains an open frontier for future
empirical study.

At the same time, both practical deployment and the evidential scope of this investigation remain
bounded by clear constraints. Because theoretical revision depends on quantitative discrepancy feedback,
reference simulation or experimental fidelity sets a ceiling on reliable inference, as discretization or
measurement artifacts could otherwise be misidentified as physical effects. For large-scale
three-dimensional or strongly coupled multiphysics systems, running repeated controlled interventions in
high-fidelity solvers also limits exploratory throughput, while model scope depends on how accessible
inputs and target observables are framed. Moreover, although eight diverse cases establish mechanistic
breadth and feasibility, they do not directly determine statistical success rates on arbitrary new
problems, run-to-run variability or the causal contribution of individual agent roles. In current
practice, the multi-role system also relies on human researchers for domain objectives, study scope,
resource allocation and key milestones, and on frontier foundation models for demanding analytical
derivations.

Looking ahead, these empirical findings point toward a broader evolution in computational and engineering
research. As foundation models and scientific computing tools continue to advance, multi-role agentic
workflows can absorb an increasing share of exploratory modeling and quantitative verification, allowing
domain scientists to concentrate on high-level physical intuition, problem framing and experimental
design. Beyond continuum mechanics, extending this inquiry paradigm to materials science, chemical
engineering and biological systems, as well as experimental domains where direct measurements supply
discrepancy feedback, offers a promising direction for future study. Ultimately, the enduring opportunity
lies in extending the generality of AI from predicting physical responses to investigating how physical
systems should be represented mathematically.

\SectionSpace
\section{Methods}

\subsection{Problem definition and model execution}

Each mechanics modeling task is defined as a tuple
\[
  \mathcal{P} = (\Omega, \mathcal{G}, \mathcal{X}_{\mathrm{acc}}, \mathcal{Y}, \mathcal{K}_0, \mathcal{O}).
\]
Here, \(\Omega\) denotes the
physical domain, \(\mathcal{G}\) specifies the governing conservation laws and initial or boundary
conditions, \(\mathbf{x}_{\mathrm{acc}} \in \mathcal{X}_{\mathrm{acc}}\) represents the accessible
engineering inputs available in engineering applications and \(\mathbf{y} \in \mathcal{Y}\) denotes the
target physical observables. Established domain knowledge, encompassing governing principles, constitutive
theory, scaling laws and existing analytical approximations, is denoted by \(\mathcal{K}_0\), while
\(\mathcal{O}\) represents a verified high-fidelity numerical reference solver or experimental benchmark.
Depending on the physical regime, \(\mathbf{x}_{\mathrm{acc}}\) encompasses geometric, material, loading
and boundary parameters, together with prescribed loading or thermal histories and initial conditions.

During diagnostic investigation, full-field internal responses from \(\mathcal{O}\) can be inspected to
expose omitted spatial, interfacial or history-dependent mechanisms. The outcome of the inquiry is an
explicit mechanics formulation \(\mathcal{M}_{\symbfit{\theta}^\star}\), defined by fixed constants or
precomputed closures \(\symbfit{\theta}^\star\), that maps accessible engineering inputs directly to
target responses as
\[
  \hat{\mathbf{y}} = \mathcal{M}_{\symbfit{\theta}^\star}(\mathbf{x}_{\mathrm{acc}}).
\]
This explicit formulation embodies
inspectable, transferable physical knowledge that executes deterministically on new~configurations~from~\(\mathbf{x}_{\mathrm{acc}}\).

\SubsectionSpace
\subsection{AI-assisted task design and multi-role research organization}

Model discovery across all eight mechanics cases is conducted through a multi-role agentic AI system
supervised by a human researcher. The human researcher directs overall scientific objectives, strategic
scope, computational resources and key research milestones. Research planning is performed by OpenAI
GPT-6 Pro, which conducts literature scoping, frames each mechanics problem, identifies established
domain references and high-fidelity numerical models and compiles a structured task package. Each task
package encodes core experimental design principles, separating full-field diagnostic inspection from
accessible engineering inputs and partitioning diagnostic regimes from confirmation configurations or
histories with withheld reference responses. Task packages also incorporate paired diagnostic cases that
discriminate competing physical explanations, such as holding coated wafer area fixed while introducing
geometric eccentricity or reversing transient supply and loading sequences. Where appropriate, task
packages also list candidate physical hypotheses, illustrative controlled interventions or parsimony
budgets on auxiliary state variables while leaving internal state-variable definitions, additional
diagnostic tests, closure choices and mathematical derivations open to the autonomous discovery team.

Autonomous theoretical derivation, numerical exploration, formulation synthesis, solver implementation
and internal verification are executed by Anthropic Claude Code inside a local scientific computing
environment supporting symbolic algebra, numerical quadrature, nonlinear root-finding and scripted
finite-element or partial differential equation solvers. Within Claude Code, Claude Fable 5.2 operating
at high reasoning effort coordinates each investigation, integrates evidence and resolves key modeling
decisions. Self-contained derivations, numerical scripts, testing, analysis and internal review are
delegated by default to Claude Opus 5.5 subagents operating at extra-high reasoning effort. When
unusually demanding derivations, unresolved contradictions or consequential modeling decisions arise,
the Claude Fable 5.2 coordinator determines whether to assign those tasks to Claude Fable 5.2 subagents
at high reasoning effort in place of Claude Opus 5.5. Across all eight cases, all iterative refinement
occurs autonomously inside this coordinator-worker loop after initial task deployment, spanning tens of
thousands of recorded tool calls through final prediction lock and subsequent post-lock checks
(\ActivityFigure{}), with four representative scientific episodes enlarged in Fig.~\ref{fig:episodes}.
Where an investigation progressed across staged locks or where confirmation tests with withheld
references exposed a modeling gap prior to final lock, such as staged progression in notch plasticity
and layered contact or pre-lock revision following failed blind tests in shell buckling, those
transitions are preserved directly in the activity timelines (\ActivityFigure{}). Upon completion,
OpenAI GPT-6 Pro serves as a reviewing group independent of the Claude discovery team and interfacing
with the human researcher, assessing scientific completeness, physical assumptions and confirmation
evidence, ensuring that each finalized formulation remains fixed and designing matched external
literature benchmarks. Exact model configurations, task specifications and representative workflow
records are compiled in Supplementary Notes~1 and~2.

\SubsectionSpace
\subsection{Scientific reasoning, model derivation and refinement}

Autonomous discovery across all eight cases is guided by a pre-supplied set of general scientific
research guidelines (Supplementary Note~1) that specify standards for mechanistic diagnosis, derivation
and verification while leaving physical hypotheses, numerical interventions and mathematical forms open
to autonomous agent decision. Within these shared guidelines, Claude Code iteratively combines
theoretical analysis, controlled numerical experimentation, mathematical derivation and physical
verification according to the demands of each mechanics problem (Fig.~\ref{fig:design}c and
\ActivityFigure{}).

Each investigation begins by grounding the problem in established domain knowledge \(\mathcal{K}_0\),
drawing on conservation laws, asymptotic theory or existing analytical approximations \(\mathcal{M}_0 \in
\mathcal{K}_0\) as a starting physical reference. Across the eight problems studied here, the agents adopt
established analytical approximations to expose where current theory breaks down, explicitly stating their
underlying assumptions, domain and variables. Implementation and discretization settings in
\(\mathcal{O}\) are verified first so that discrepancies between initial theoretical predictions and
reference responses \(\mathbf{y}_{\mathrm{ref}}\) across diagnostic conditions
\(\mathcal{D}_{\mathrm{diag}} \subset \mathcal{X}_{\mathrm{acc}}\) isolate genuine physical modeling gaps.
In mechanism investigation, competing physical explanations for the structured residuals are tested
through falsifiable numerical interventions in \(\mathcal{O}\), isolating dominant physical drivers and
distinguishing genuine coupling or coexisting mechanisms from error cancellation.

In mathematical derivation, identified physical mechanisms are expressed directly through governing
conservation laws, equilibrium or compatibility operators, dimensional scaling and boundary conditions to
construct an explicit formulation strictly in terms of \(\mathbf{x}_{\mathrm{acc}}\). Depending on the
controlling physics, this deductive synthesis produces analytical relations, exact classical solutions,
nonlocal structural closures, coupled boundary-value solvers, semi-analytical solvers or state-evolution
laws. In physical verification and refinement, derived formulations are examined against dimensional
homogeneity, symmetry and reciprocity, limiting convergence toward known regimes and structured residual
patterns across diagnostic conditions. Mirroring iterative theoretical refinement in continuum mechanics,
persistent residual structure or physically inconsistent behavior guides targeted revision of governing
assumptions, refinement of secondary corrections or enrichment of the state representation. Once the
derived formulation achieves physical consistency and quantitative fidelity across diagnostic regimes, its
mathematical structure and parameters are fixed as numerical code for independent confirmation and
evaluation of its limits of validity.

\SubsectionSpace
\subsection{Verification, benchmarking and evaluation of limits of validity}

Before confirmation testing, each derived formulation and its parameters \(\symbfit{\theta}^{\star}\)
are fixed. Confirmation tests evaluate physical configurations, material combinations, geometries and
loading or supply histories held separate from model construction. When a newly tested regime exposes an
unmodeled mechanism and leads to a revised formulation, the updated model is confirmed on fresh
configurations independent of all previously inspected regimes. Each formulation is derived
independently of external literature comparators and remains fixed throughout benchmarking.

Numerical simulation serves three distinct roles across this study, kept clearly separated by scientific
function in both study design and reporting. During autonomous discovery, high-fidelity simulations on
the diagnostic regimes supply physical evidence to expose omitted mechanisms and discriminate among
competing hypotheses. During evaluation, converged high-fidelity reference solutions, verified through
mesh-refinement convergence, numerical uncertainty quantification and independent solver or experimental
cross-checks where available, serve solely as the common quantitative standard for all methods.
Separately, simulation-based methods, including nonlinear shell finite elements, hybrid finite-element
and isogeometric schemes, discrete transient solvers and full-order continuation implementations, are
benchmarked as competing predictors alongside the discovered formulations, classical approximations,
recent specialized methods and empirical or data-driven baselines. Incorporating simulation-based
methods establishes a demanding benchmark that tests whether explicit formulations derived through
physical reasoning can preserve the predictive fidelity of discretized numerical computation for target
observables under matched physical definitions. Across confirmation suites, predictions from the
discovered formulations and pre-specified comparators were locked before the corresponding high-fidelity
reference responses were generated or opened. Case-specific isolation protocols differed as documented
in Supplementary Notes~1 and~2: several tasks supplied confirmation input schedules in advance while
withholding reference responses, wafer warpage permitted precomputing and sealing three-dimensional
references until after prediction lock, and shell buckling involved disclosed incomplete blinding of
workers executing reference runs. Where coupled benchmark conditions exceed the physical assumptions of
explicit formulations available in the surveyed literature, adapted or extrapolated comparators are
marked explicitly in Fig.~\ref{fig:benchmarks} and Extended Data Table~\BenchmarkLink{}, and
case-specific reference constraints, literature assumptions and calibration setups are documented in
Supplementary Notes~3–10.

Predictive accuracy is quantified using metrics matched to the physical
scale of each observable, including absolute deviations near zero crossings, spatial profile errors,
trajectory norms and relative errors normalized by classical or reference scales. Across the benchmark
suite, normalized error reductions relative to the starting analytical approximations provide a common
measure for cross-case comparison.

To delineate practical limits of validity, each finalized formulation is further evaluated under targeted
conditions extending beyond its explicit physical premises. Across the eight cases, these tests span
lateral edge proximity, symmetry-breaking bifurcation, closely spaced geometric imperfections, altered
clamping modes, cumulative plastic ratcheting, steep transient ramps and shifted loading baselines,
linking observed accuracy breakdowns directly to specific physical assumptions.

\SubsectionSpace
\subsection{Mechanics benchmark suite}

To probe agentic inquiry across fundamentally different physical and mathematical challenges, the
benchmark suite was selected to span distinct governing equations, material and geometric nonlinearities,
unilateral boundary couplings, transient transport, instability phenomena and diverse forms of physical
memory. Specifically, the eight mechanics problems cover small-strain elastoplasticity, unilateral
interfacial contact, sequentially coupled thermoplasticity, geometrically nonlinear thermoelasticity,
transient linear heat conduction, compressible elastohydrodynamic lubrication, imperfection-sensitive
thin-shell stability and plastic-wake fatigue crack growth (\ModelAndBenchmarkTables{}). In each case,
an established analytical approximation serves as the starting physical reference alongside a verified
high-fidelity numerical solver \(\mathcal{O}\) matched to the governing physics. Across the five
solid-mechanics and thermal problems, these references are finite-element solvers for incremental
\(J_{2}\) plasticity, axisymmetric and three-dimensional elastic contact, sequentially coupled
thermoplastic welding, nonlinear thermoelastic continua and transient finite-domain heat conduction. The
remaining three cases use a conservative compressible Reynolds-elastic solver, a full-circumference
cubic-spline Donnell-von Kármán continuation solver with augmented Hessian stability checks and a
plane-stress Dugdale strip-yield wake solver. Across representative solid-mechanics and thermomechanical
cases, independent commercial finite-element cross-checks and published experimental benchmarks complement
the primary reference solvers.

Complete mathematical derivations, governing equations, parameter tables, reference discretizations,
literature comparisons and per-scenario accuracy results for all eight mechanics problems are provided
in Supplementary Notes~3–10. \ModelTables{} summarize the physical problems, omitted mechanisms and
discovered mathematical forms, while Extended Data Table~\BenchmarkLink{} compares prediction errors by
observable and test condition across all eight cases.

\SectionSpace
\pdfbookmark[1]{Data and code availability}{availability}
\section*{Data and code availability}
The data and code supporting this study are being prepared for public release.

\Needspace{4\baselineskip}
\pdfbookmark[1]{Supplementary Information}{supplementary}
\section*{Supplementary Information}
\begingroup
\rightskip=0pt plus 0.31\linewidth
\parfillskip=0pt plus 0.09\linewidth
The Supplementary Information has been prepared separately and is not included in this version of the preprint.\par
\endgroup

\par\Needspace{7\baselineskip}
\pdfbookmark[1]{References}{references}
\begingroup
\interlinepenalty=10000

\endgroup
\begingroup
\renewcommand{\SectionSpace}{\Needspace{3\baselineskip}}
\setlength{\parskip}{0pt}\titlespacing*{\section}{0pt}{10pt plus 1pt minus 1pt}{3pt}

\SectionSpace
\section{Acknowledgements}
\begingroup
\hyphenpenalty=10000\relax
\frenchspacing
\spaceskip=0.25em plus 0.165em minus 0.125em\relax
\noindent{%
W.Y.~acknowledges support from the Agency for Science, Technology and Research (A*STAR), Singapore,
under its Individual Research Project (grant no.~M24N7c0082) and from the Science and Technology
Project of Jiangsu Province, China (grant no.~BZ2022056). C.S.~acknowledges support from the
National University of Singapore through its President’s Graduate Fellowship.%
}\par
\endgroup

\SectionSpace
\section{Author contributions}
\noindent{%
C.S.: conceptualization, methodology, software, investigation, formal analysis, validation,
visualization and writing—original draft. Z.H.: formal analysis and validation. D.H.: investigation
and validation. H.Y.C.: validation. W.Y.: conceptualization, supervision, project administration,
resources, funding acquisition and writing—review and editing.%
}

\SectionSpace
\section{Competing interests}
\noindent{%
The authors declare no competing interests.%
}

\SectionSpace
\section{AI Use Declaration}
\noindent{%
The use of agentic AI in problem planning, scientific investigation, model discovery and
scientific review is described in the Methods. OpenAI ChatGPT and Google Gemini were also used to
assist with manuscript drafting, revision and language refinement. AI-assisted programming tools
were used in preparing scientific visualizations from research data and computational records.
The authors reviewed and verified the content and take full responsibility for the accuracy and
integrity of the work.%
}

\endgroup
\clearpage
\begingroup
\pagestyle{empty}
\hypersetup{pdfview=Fit,citecolor=black}
\newgeometry{top=12.5mm,bottom=12.5mm,left=12mm,right=12mm,footskip=8mm}
\begingroup
\renewcommand{\figurename}{Extended Data Fig.}
\renewcommand{\theHfigure}{extended.\arabic{figure}}
\setcounter{figure}{0}
\renewcommand{\CaptionStyle}{\fontsize{8.6}{10.15}\selectfont}
\begin{figure}[p]
  \centering
  \begin{minipage}{180mm}
  \setlength{\parskip}{0pt}
  \centering
  \pdfbookmark[1]{Extended Data Fig. 1 | Recorded research activity in eight autonomous mechanics investigations}{edactivity}
  \hypertarget{activityfigure}{}
  \includegraphics[width=\linewidth]{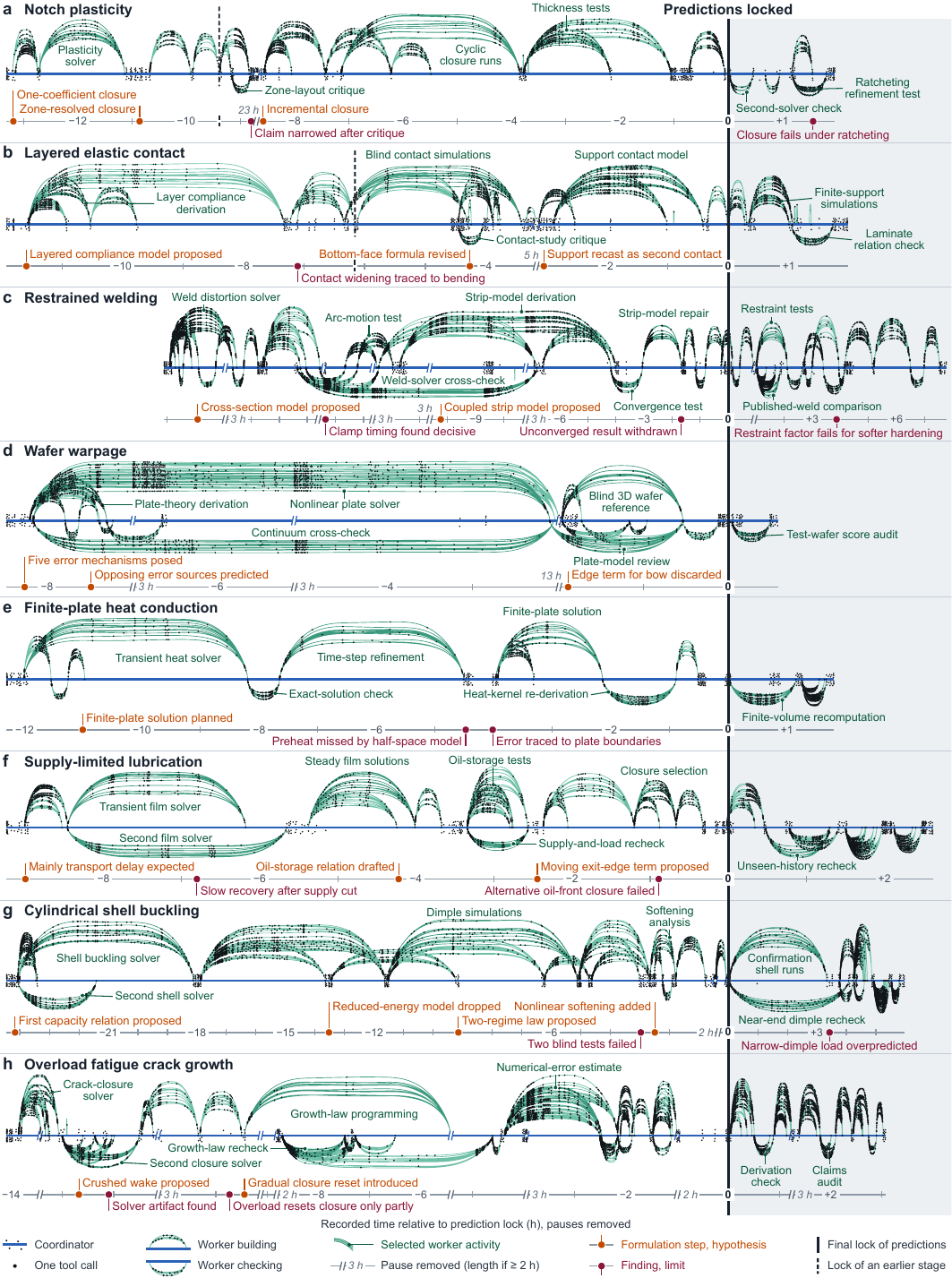}\par
  \caption[Recorded research activity in eight autonomous mechanics investigations]{\textbf{Recorded research activity in eight autonomous mechanics investigations.}
\textbf{a–h,} Each row traces one investigation on its own time scale. The solid vertical line marks the
final prediction lock. Dashed lines mark earlier locks in \textbf{a} and \textbf{b}. Shading denotes activity
after the final lock. The blue line tracks the coordinator. Green bundles trace individual worker assignments
from launch or recall to return, with work on models, code and reports above the line and checks below it.
Black dots mark 30,078 tool calls at their recorded times. Green labels identify selected worker activities.
Orange labels above each time axis mark hypotheses and changes to formulations. Dark red labels below it
mark findings, failed tests, revised judgments and limits of validity. Double strokes mark gaps of more than 30~min omitted from the timeline, with durations labeled when at least 2~h.
The number, height and spread of strands within a bundle and the vertical
positions of dots carry no quantitative meaning.}
  \end{minipage}
\end{figure}
\clearpage
\endgroup

\newgeometry{margin=0pt,noheadfoot}
\setlength{\parskip}{0pt}
\setlength{\parindent}{0pt}
\newcommand{\SourceAt}[3]{\put(#1,-#2){\makebox[0pt][l]{\kern-.37em\citenum{#3}}}}
\newcommand{\TableCitations}[2]{%
  \makebox[0pt][l]{%
    \hspace*{-0.02mm}\raisebox{296.98mm}[0pt][0pt]{%
      \setlength{\unitlength}{1bp}%
      \normalfont\fontsize{#1}{#1}\selectfont
      \spaceskip=0pt \xspaceskip=0pt
      \begin{picture}(0,0)%
        #2%
      \end{picture}%
    }%
  }%
}

\begin{table}[!p]
\centering
\pdfbookmark[1]{Extended Data Table 1 | Key modeling insights and explicit formulations capturing previously omitted physical effects.}{edbookmark1}%
\hypertarget{table1}{}%
\TableCitations{6.2}{%
  \SourceAt{535.08}{199.73}{Hencky1924}%
  \SourceAt{522.78}{568.28}{Carslaw1959}%
}%
\includegraphics[width=209.96mm,height=296.96mm]{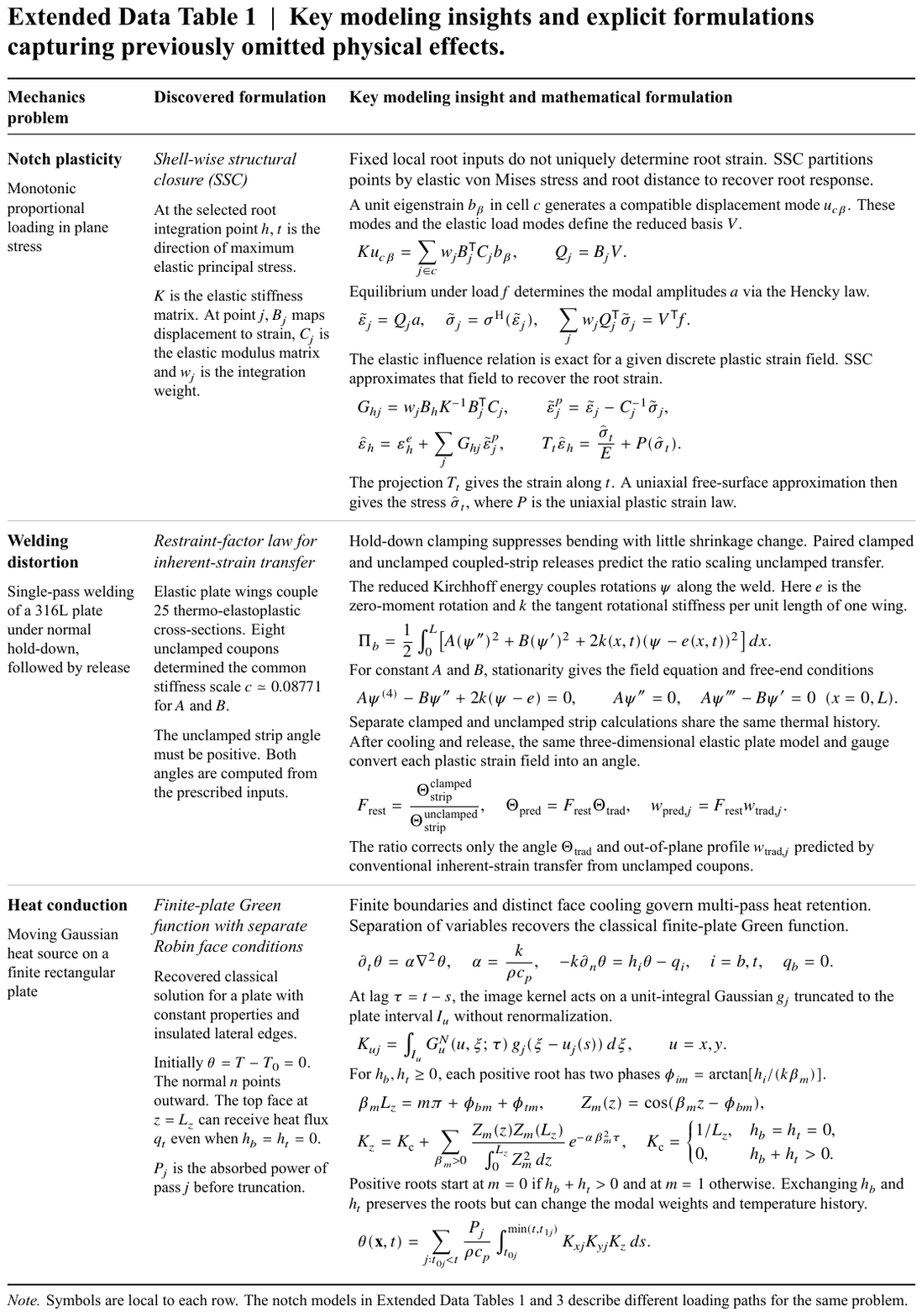}
\end{table}

\begin{table}[!p]
\centering
\pdfbookmark[1]{Extended Data Table 2 | Local effects and global structural response}{edbookmark2}%
\hypertarget{table2}{}%
\TableCitations{6.2}{%
  \SourceAt{499.18}{160.43}{Freund2000}%
}%
\includegraphics[width=209.96mm,height=296.96mm]{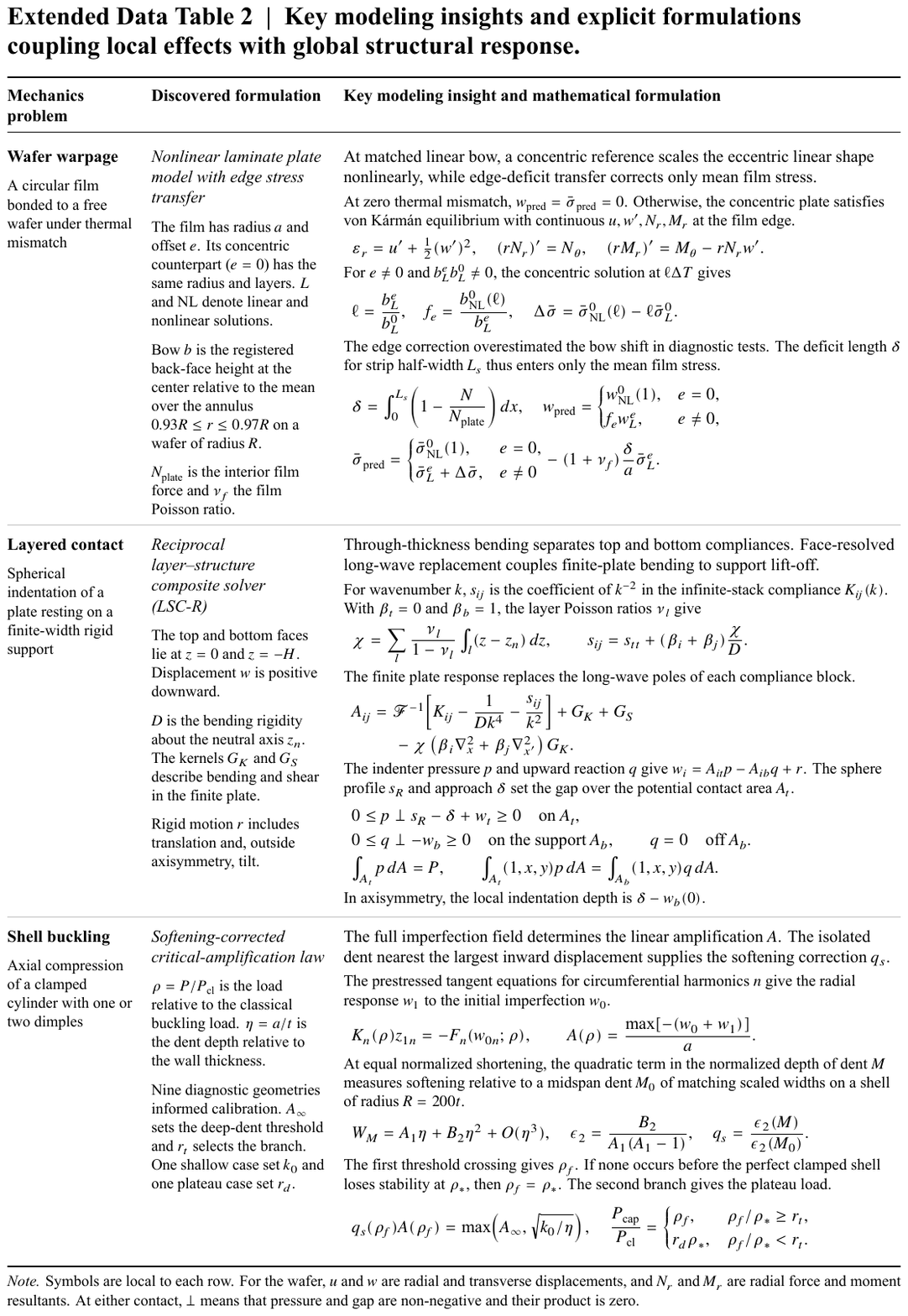}
\end{table}

\begin{table}[!p]
\centering
\pdfbookmark[1]{Extended Data Table 3 | Physical memory under variable loading and supply}{edbookmark3}%
\hypertarget{table3}{}%
\TableCitations{6.2}{%
  \SourceAt{220.40}{413.257}{Dugdale1960}%
  \SourceAt{218.75}{435.367}{Newman1981}%
  \SourceAt{472.00}{432.485}{Newman1981}%
}%
\includegraphics[width=209.96mm,height=296.96mm]{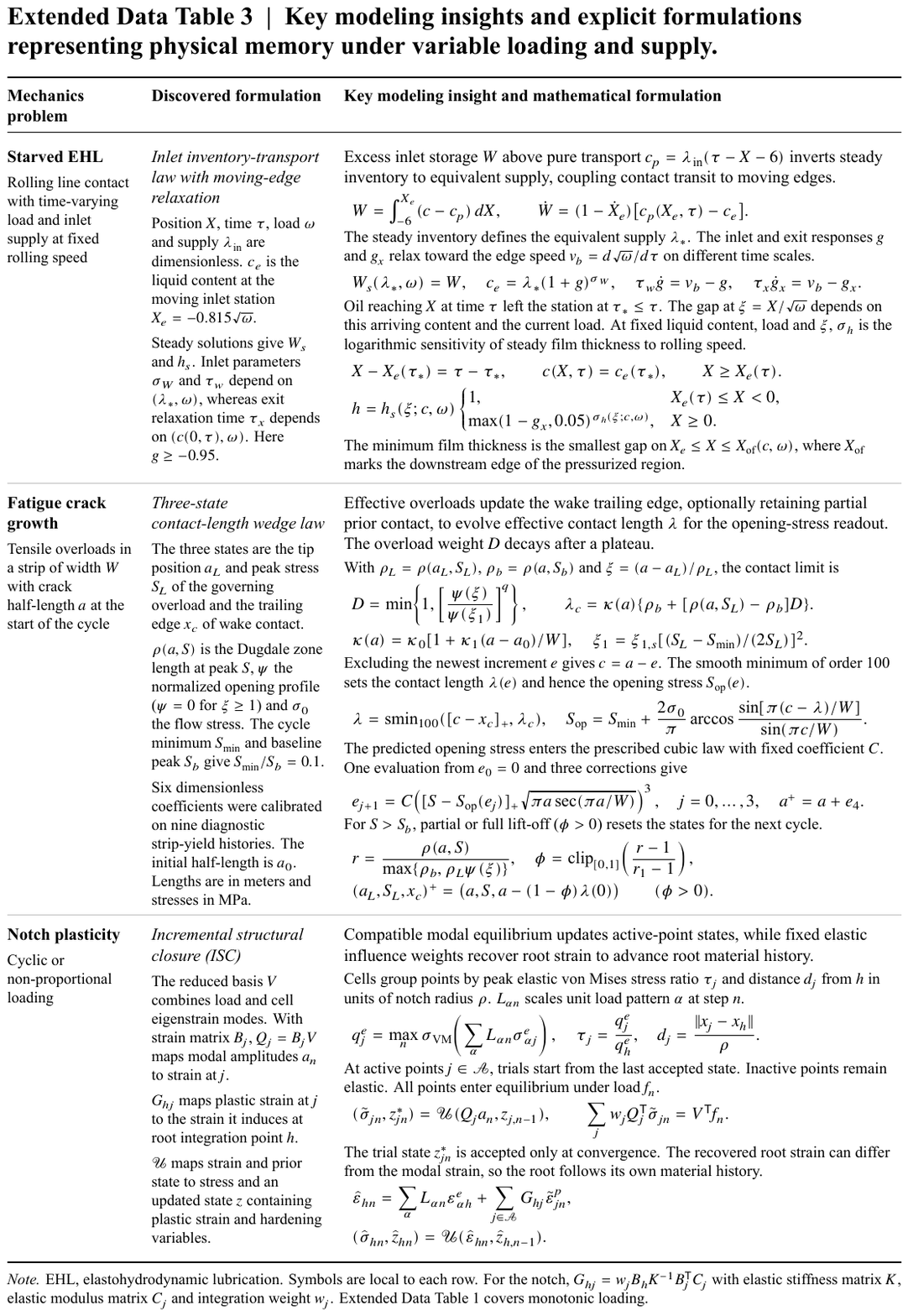}
\end{table}

\begin{table}[!p]
\centering
\pdfbookmark[1]{Extended Data Table 4 | Prediction errors across eight mechanics problems.}{edbookmark4}%
\hypertarget{table4}{}%
\TableCitations{5.0}{%
  \SourceAt{189.420}{70.404}{Neuber1961,Ince2013}%
  \SourceAt{260.220}{70.404}{Palchoudhary2025}%
  \SourceAt{306.070}{70.404}{Ince2026}%
  \SourceAt{359.160}{70.404}{Ince2026}%
  \SourceAt{405.820}{70.404}{Gautier2024}%
  \SourceAt{489.320}{70.404}{Grossi2025}%
  \SourceAt{193.090}{138.911}{Hertz1882}%
  \SourceAt{255.390}{146.841}{Chen2026}%
  \SourceAt{309.190}{146.841}{Jin2025}%
  \SourceAt{393.670}{138.911}{Yuan2025}%
  \SourceAt{480.340}{138.911}{Yuan2025}%
  \SourceAt{286.770}{263.135}{Mochizuki2018}%
  \SourceAt{380.420}{263.135}{Mao2025}%
  \SourceAt{466.100}{263.135}{Liang2025}%
  \SourceAt{194.320}{332.094}{Stoney1909}%
  \SourceAt{263.720}{332.094}{Zhang2024}%
  \SourceAt{311.180}{340.024}{Liu2025}%
  \SourceAt{361.990}{340.024}{Sun2025}%
  \SourceAt{485.890}{332.094}{Zhang2024}%
  \SourceAt{204.650}{426.400}{Carslaw1959}%
  \SourceAt{284.780}{434.536}{Cetin2021}%
  \SourceAt{390.830}{426.400}{Yang2020,Yang2025,Yang2026}%
  \SourceAt{481.120}{434.536}{Yang2026}%
  \SourceAt{199.710}{510.423}{Marian2023}%
  \SourceAt{252.893}{510.423}{Liu2016}%
  \SourceAt{308.687}{510.423}{Carrer2026}%
  \SourceAt{364.980}{510.423}{Duan2025}%
  \SourceAt{233.790}{605.379}{Koiter1945}%
  \SourceAt{295.230}{605.379}{Koiter1945}%
  \SourceAt{339.570}{605.379}{Gu2024}%
  \SourceAt{404.360}{605.379}{Li2026}%
  \SourceAt{481.300}{597.448}{Li2026}%
  \SourceAt{180.630}{649.915}{Paris1963}%
  \SourceAt{234.140}{649.915}{Wheeler1972}%
  \SourceAt{294.040}{657.855}{AFGROW}%
  \SourceAt{343.560}{657.855}{Cui2025}%
  \SourceAt{395.860}{657.855}{Calik2027}%
  \SourceAt{478.720}{657.855}{Cong2026}%
  \SourceAt{377.926}{743.788}{Liu2016}%
  \SourceAt{555.684}{751.638}{Carrer2026}%
  \SourceAt{305.968}{759.489}{Duan2025}%
  \SourceAt{328.593}{774.887}{Li2026}%
  \SourceAt{291.874}{790.166}{Paris1963}%
  \SourceAt{470.374}{798.017}{Calik2027}%
  \SourceAt{424.817}{805.867}{Cong2026}%
}%
\includegraphics[width=209.96mm,height=296.96mm]{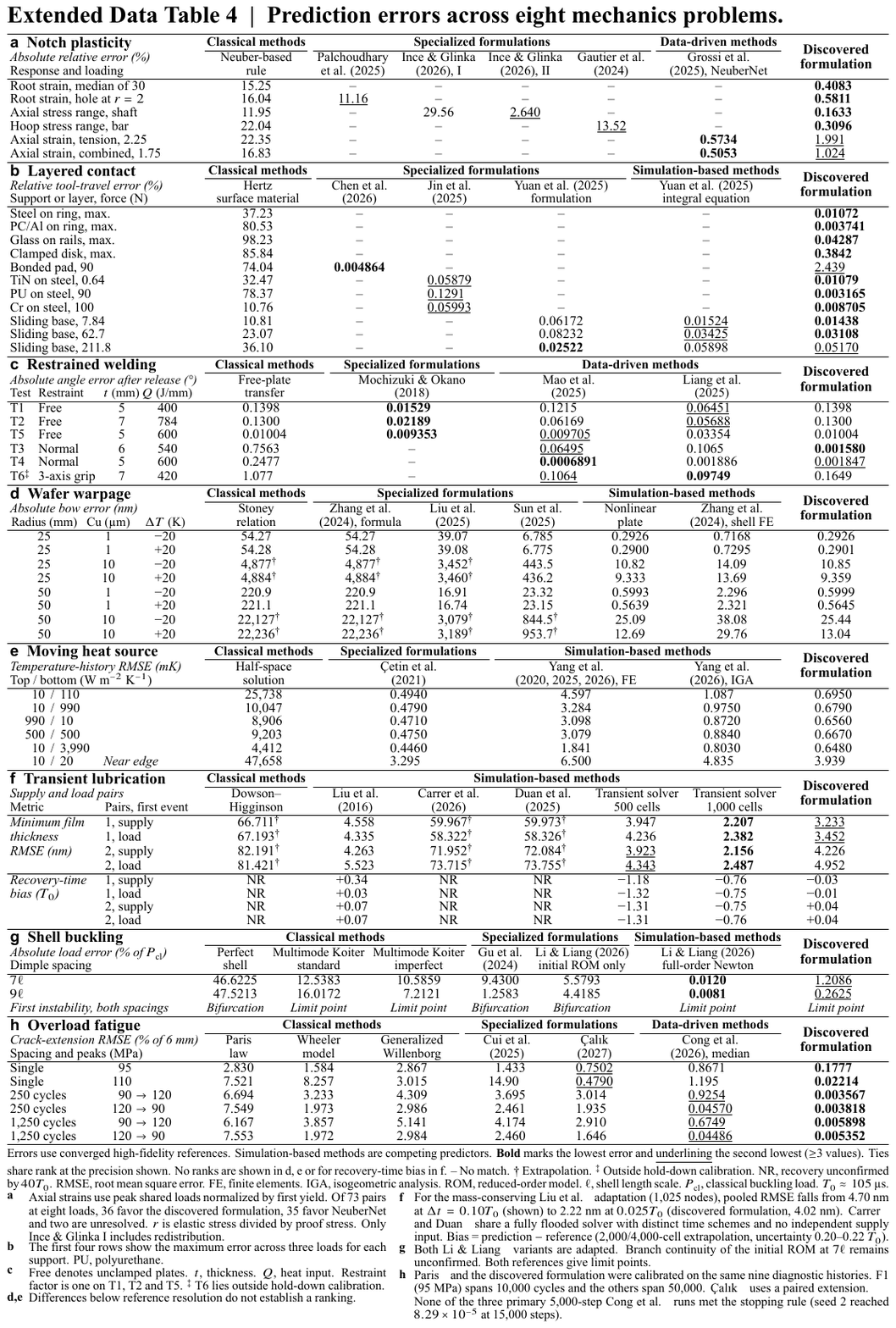}
\end{table}
\clearpage
\endgroup


\begin{thebibliography}{60}

\bibitem{Chen2017Fracture}
Chen, C.-H., Bouchbinder, E. \& Karma, A.
\href{https://doi.org/10.1038/nphys4237}{Instability in dynamic fracture and the failure of the classical theory of cracks.}
\textit{Nat. Phys.}~\textbf{13}, \mbox{1186--1190 (2017)}.

\bibitem{Yan2021Shell}
Yan, D., Pezzulla, M., Cruveiller, L., Abbasi, A. \& Reis, P.~M.
\href{https://doi.org/10.1038/s41467-021-22776-y}{Magneto-active elastic shells with tunable buckling strength.}
\textit{Nat. Commun.}~\textbf{12}, \mbox{2831 (2021)}.

\bibitem{Yu1990}
Yu, H.~Y., Sanday, S.~C. \& Rath, B.~B.
\href{https://doi.org/10.1016/0022-5096(90)90038-6}{The effect of substrate on the elastic properties of films determined by the indentation test — axisymmetric Boussinesq problem.}
\textit{J. Mech. Phys. Solids}~\textbf{38}, \mbox{745--764 (1990)}.

\bibitem{Freund2000}
Freund, L.~B.
\href{https://doi.org/10.1016/S0022-5096(99)00070-8}{Substrate curvature due to thin film mismatch strain in the nonlinear deformation range.}
\textit{J. Mech. Phys. Solids}~\textbf{48}, \mbox{1159--1174 (2000)}.

\bibitem{Brunton2016}
Brunton, S.~L., Proctor, J.~L. \& Kutz, J.~N.
\href{https://doi.org/10.1073/pnas.1517384113}{Discovering governing equations from data by sparse identification of nonlinear dynamical systems.}
\textit{Proc. Natl Acad. Sci. USA}~\textbf{113}, \mbox{3932--3937 (2016)}.

\bibitem{Flaschel2021}
Flaschel, M., Kumar, S. \& De Lorenzis, L.
\href{https://doi.org/10.1016/j.cma.2021.113852}{Unsupervised discovery of interpretable hyperelastic constitutive laws.}
\textit{Comput. Methods Appl. Mech. Eng.}~\textbf{381}, \mbox{113852 (2021)}.

\bibitem{Ruan2026}
Ruan, K. \textit{et al.}
\href{https://doi.org/10.1038/s43588-025-00904-8}{Discovering physical laws with parallel symbolic enumeration.}
\textit{Nat. Comput. Sci.}~\textbf{6}, \mbox{53--66 (2026)}.

\bibitem{Mianroodi2021}
Mianroodi, J.~R., Siboni, N.~H. \& Raabe, D.
\href{https://doi.org/10.1038/s41524-021-00571-z}{Teaching solid mechanics to artificial intelligence—a fast solver for heterogeneous materials.}
\textit{npj Comput. Mater.}~\textbf{7}, \mbox{99 (2021)}.

\bibitem{Lu2021}
Lu, L., Jin, P., Pang, G., Zhang, Z. \& Karniadakis, G.~E.
\href{https://doi.org/10.1038/s42256-021-00302-5}{Learning nonlinear operators via DeepONet based on the universal approximation theorem of operators.}
\textit{Nat. Mach. Intell.}~\textbf{3}, \mbox{218--229 (2021)}.

\bibitem{Yin2024}
Yin, M. \textit{et al.}
\href{https://doi.org/10.1038/s43588-024-00732-2}{A scalable framework for learning the geometry-dependent solution operators of partial differential equations.}
\textit{Nat. Comput. Sci.}~\textbf{4}, \mbox{928--940 (2024)}.

\bibitem{Raissi2019}
Raissi, M., Perdikaris, P. \& Karniadakis, G.~E.
\href{https://doi.org/10.1016/j.jcp.2018.10.045}{Physics-informed neural networks: A deep learning framework for solving forward and inverse problems involving nonlinear partial differential equations.}
\textit{J. Comput. Phys.}~\textbf{378}, \mbox{686--707 (2019)}.

\bibitem{Karniadakis2021}
Karniadakis, G.~E. \textit{et al.}
\href{https://doi.org/10.1038/s42254-021-00314-5}{Physics-informed machine learning.}
\textit{Nat. Rev. Phys.}~\textbf{3}, \mbox{422--440 (2021)}.

\bibitem{Guo2025}
Guo, Z. \textit{et al.}
\href{https://doi.org/10.1073/pnas.2516995122}{SR-LLM: An incremental symbolic regression framework driven by LLM-based retrieval-augmented generation.}
\textit{Proc. Natl Acad. Sci. USA}~\textbf{122}, \mbox{e2516995122 (2025)}.

\bibitem{Naegele2026}
Nägele, M. \& Marquardt, F.
\href{https://doi.org/10.1103/xnqc-q6nt}{Agentic exploration of physics models.}
\textit{Phys. Rev. X}~\textbf{16}, \mbox{031002 (2026)}.

\bibitem{RomeraParedes2024}
Romera-Paredes, B. \textit{et al.}
\href{https://doi.org/10.1038/s41586-023-06924-6}{Mathematical discoveries from program search with large language models.}
\textit{Nature}~\textbf{625}, \mbox{468--475 (2024)}.

\bibitem{Lu2026Scientist}
Lu, C. \textit{et al.}
\href{https://doi.org/10.1038/s41586-026-10265-5}{Towards end-to-end automation of AI research.}
\textit{Nature}~\textbf{651}, \mbox{914--919 (2026)}.

\bibitem{Boiko2023}
Boiko, D.~A., MacKnight, R., Kline, B. \& Gomes, G.
\href{https://doi.org/10.1038/s41586-023-06792-0}{Autonomous chemical research with large language models.}
\textit{Nature}~\textbf{624}, \mbox{570--578 (2023)}.

\bibitem{Ni2024}
Ni, B. \& Buehler, M.~J.
\href{https://doi.org/10.1016/j.eml.2024.102131}{MechAgents: Large language model multi-agent collaborations can solve mechanics problems, generate new data, and integrate knowledge.}
\textit{Extreme Mech. Lett.}~\textbf{67}, \mbox{102131 (2024)}.

\bibitem{Deotale2026}
Deotale, R. \textit{et al.}
\href{https://doi.org/10.1016/j.cma.2026.118985}{ALL-FEM: agentic large language models fine-tuned for finite element methods.}
\textit{Comput. Methods Appl. Mech. Eng.}~\textbf{457}, \mbox{118985 (2026)}.

\bibitem{Ma2024SGA}
Ma, P. \textit{et al.}
\href{https://proceedings.mlr.press/v235/ma24m.html}{LLM and simulation as bilevel optimizers: a new paradigm to advance physical scientific discovery.}
In \textit{Proc. 41st International Conference on Machine Learning} \textbf{235}, \mbox{33940--33962} (PMLR, 2024).

\bibitem{Tacke2026}
Tacke, M. \textit{et al.}
\href{https://doi.org/10.1007/s44379-026-00099-3}{LLM-driven design of physics-constrained constitutive models: two agents are better than one.}
\textit{Mach. Learn. Comput. Sci. Eng.}~\textbf{2}, \mbox{51 (2026)}.

\bibitem{Ince2026}
Ince, A. \& Glinka, G.
\href{https://doi.org/10.1016/j.tafmec.2026.105851}{Three-dimensional modeling framework for elastic-plastic stress-strain prediction ahead of notches under general multiaxial loading.}
\textit{Theor. Appl. Fract. Mech.}~\textbf{147}, \mbox{105851 (2026)}.

\bibitem{Palchoudhary2025}
Palchoudhary, A., Peter, S., Maurel, V., Ovalle, C. \& Kerfriden, P.
\href{https://doi.org/10.1007/s00466-024-02561-6}{A plastic correction algorithm for full-field elasto-plastic finite element simulations: critical assessment of predictive capabilities and improvement by machine learning.}
\textit{Comput. Mech.}~\textbf{75}, \mbox{1263--1293 (2025)}.

\bibitem{Gautier2024}
Gautier, E., Levieil, B., Calloch, S. \& Doudard, C.
\href{https://doi.org/10.1016/j.ijfatigue.2024.108194}{A new adjustable localization operator method to compute local stresses and strains at notched bodies under multiaxial cyclic loading.}
\textit{Int. J. Fatigue}~\textbf{182}, \mbox{108194 (2024)}.

\bibitem{Gu2026}
Gu, C.-Y. \textit{et al.}
\href{https://doi.org/10.1016/j.ijmecsci.2026.111361}{Nonlinear warpage modeling of dielectric-controlled carrier wafers.}
\textit{Int. J. Mech. Sci.}~\textbf{314}, \mbox{111361 (2026)}.

\bibitem{Zhang2024}
Zhang, Z., Zhao, X., Zhao, K., Ji, Q. \& Wang, C.
\href{https://doi.org/10.1016/j.tws.2024.112528}{Warpage analysis of multilayer thin film/substrate systems using the Eigenstrain method.}
\textit{Thin-Walled Struct.}~\textbf{205}, \mbox{112528 (2024)}.

\bibitem{Liu2025}
Liu, H. \textit{et al.}
\href{https://doi.org/10.1016/j.euromechsol.2025.105608}{Non-linear deformation mechanism of circular thin film/substrate systems under film stress.}
\textit{Eur. J. Mech. A Solids}~\textbf{111}, \mbox{105608 (2025)}.

\bibitem{Mao2025}
Mao, Z., Liang, W., Yuan, F. \& Deng, D.
\href{https://doi.org/10.1016/j.jmapro.2025.03.110}{Predicting welding deformation of mild steel bead-on-plate joints by means of artificial neural network and inherent strain method.}
\textit{J. Manuf. Process.}~\textbf{142}, \mbox{424--439 (2025)}.

\bibitem{Liang2025}
Liang, W., Mao, Z. \& Deng, D.
\href{https://doi.org/10.1016/j.rineng.2025.107038}{Predicting welding deformation of panel structure using inherent strain method with consideration of structural restraint.}
\textit{Results Eng.}~\textbf{27}, \mbox{107038 (2025)}.

\bibitem{Marian2023}
Marian, M. \textit{et al.}
\href{https://doi.org/10.1007/s40544-022-0641-6}{Predicting EHL film thickness parameters by machine learning approaches.}
\textit{Friction}~\textbf{11}, \mbox{992--1013 (2023)}.

\bibitem{Li2026}
Li, Z. \& Liang, K.
\href{https://doi.org/10.1016/j.cma.2025.118704}{Buckling analysis of 3D thin-walled structures using the Koiter-Newton method with a novel a posteriori imperfection treatment.}
\textit{Comput. Methods Appl. Mech. Eng.}~\textbf{451}, \mbox{118704 (2026)}.

\bibitem{Gu2024}
Gu, W., Fan, H. \& Hou, Y.
\href{https://doi.org/10.1016/j.tws.2024.112410}{Simulating the effects of geometric imperfections on the buckling of axially compressed cylindrical shells through reducing localized stiffness.}
\textit{Thin-Walled Struct.}~\textbf{205}, \mbox{112410 (2024)}.

\bibitem{Cui2025}
Cui, P., Zhang, J. \& Guo, W.
\href{https://doi.org/10.1016/j.ijfatigue.2025.109042}{A theoretical model for three-dimensional fatigue crack closure and growth under variable amplitude loadings.}
\textit{Int. J. Fatigue}~\textbf{199}, \mbox{109042 (2025)}.

\bibitem{Calik2027}
Çalık, A.
\href{https://doi.org/10.1016/j.engfracmech.2026.112803}{Potential-drop-informed variational modelling of single-overload fatigue crack growth using dual-rate spatial memory.}
\textit{Eng. Fract. Mech.}~\textbf{349}, \mbox{112803 (2027)}.

\bibitem{Cong2026}
Cong, J., Li, X., Li, H., Liu, Z. \& Zhou, S.
\href{https://doi.org/10.1016/j.tafmec.2026.105722}{PINN-based prediction of fatigue crack growth in welded 2024-T4 aluminum alloy joints under overload conditions.}
\textit{Theor. Appl. Fract. Mech.}~\textbf{146}, \mbox{105722 (2026)}.

\bibitem{Jin2025}
Jin, Z. \textit{et al.}
\href{https://doi.org/10.1016/j.ijmecsci.2024.109902}{Spherical indentation over multilayered transversely isotropic media with imperfect interfaces.}
\textit{Int. J. Mech. Sci.}~\textbf{287}, \mbox{109902 (2025)}.

\bibitem{Yuan2025}
Yuan, W., Ding, Y., Bian, J. \& Wang, G.
\href{https://doi.org/10.1016/j.mechmat.2025.105502}{General load-depth relations for spherical, conical, and flat-ended cylindrical indentations of soft elastic layers: From ultra-thin-film to half-space.}
\textit{Mech. Mater.}~\textbf{211}, \mbox{105502 (2025)}.

\bibitem{Cetin2021}
Çetin, B., Kuşcu, Y.~F., Çetin, B., Tümüklü, Ö. \& Cole, K.~D.
\href{https://doi.org/10.1016/j.ijheatmasstransfer.2020.120692}{Semi-analytical source (SAS) method for 3-D transient heat conduction problems with moving heat source of arbitrary shape.}
\textit{Int. J. Heat Mass Transf.}~\textbf{165}, \mbox{120692 (2021)}.

\bibitem{Yang2020}
Yang, Y., van Keulen, F. \& Ayas, C.
\href{https://doi.org/10.1016/j.addma.2019.100955}{A computationally efficient thermal model for selective laser melting.}
\textit{Addit. Manuf.}~\textbf{31}, \mbox{100955 (2020)}.

\bibitem{Yang2026}
Yang, Y., Ji, Y., Möller, M. \& Ayas, C.
\href{https://doi.org/10.1016/j.cma.2026.118992}{Efficient thermal simulation in metal additive manufacturing via semi-analytical isogeometric analysis.}
\textit{Comput. Methods Appl. Mech. Eng.}~\textbf{457}, \mbox{118992 (2026)}.

\bibitem{Grossi2025}
Grossi, T., Beghini, M. \& Benedetti, M.
\href{https://doi.org/10.1038/s44172-025-00549-5}{NeuberNet: a neural operator solving elastic-plastic partial differential equations at V-notches from low-fidelity elastic simulations.}
\textit{Commun. Eng.}~\textbf{4}, \mbox{218 (2025)}.

\bibitem{Stoney1909}
Stoney, G.~G.
\href{https://doi.org/10.1098/rspa.1909.0021}{The tension of metallic films deposited by electrolysis.}
\textit{Proc. R. Soc. Lond. A}~\textbf{82}, \mbox{172–175 (1909)}.

\bibitem{Sun2025}
Sun, K., Shou, C., Chen, J. \& Sun, C.
\href{https://doi.org/10.1016/j.ijsolstr.2025.113379}{Characterization of residual stress distribution of film/substrate structure with elastic boundary: theoretical modeling and experimental identification.}
\textit{Int. J. Solids Struct.}~\textbf{316}, \mbox{113379 (2025)}.

\bibitem{Liu2016}
Liu, H., Zhu, C., Sun, Z. \& Song, C.
\href{https://doi.org/10.1016/j.triboint.2015.07.030}{Starved lubrication of a spur gear pair.}
\textit{Tribol. Int.}~\textbf{94}, \mbox{52–60 (2016)}.

\bibitem{Carrer2026}
Carrer, L., Visnadi, L.~B., Tsuha, N.~A.~H., Cavalca, K.~L. \& Castro, H.~F.~D.
\href{https://doi.org/10.1016/j.mechmachtheory.2025.106334}{A novel model of lubricated contact for spur gears.}
\textit{Mech. Mach. Theory}~\textbf{220}, \mbox{106334 (2026)}.

\bibitem{Duan2025}
Duan, L. \textit{et al.}
\href{https://doi.org/10.1016/j.triboint.2025.110758}{Time-varying transient EHL behaviors of spur gear pairs considering tooth waviness extracted by gaussian filter.}
\textit{Tribol. Int.}~\textbf{210}, \mbox{110758 (2025)}.

\bibitem{Hencky1924}
Hencky, H.
\href{https://doi.org/10.1002/zamm.19240040405}{Zur Theorie plastischer Deformationen und der hierdurch im Material hervorgerufenen Nachspannungen.}
\textit{Z. Angew. Math. Mech.}~\textbf{4}, \mbox{323–334 (1924)}.

\bibitem{Carslaw1959}
Carslaw, H.~S. \& Jaeger, J.~C.
\href{https://obnb.uk/p12604558-conduction-of-heat-in-solids}{Conduction of Heat in Solids.}
2nd edn (Clarendon Press, 1959).

\bibitem{Dugdale1960}
Dugdale, D.~S.
\href{https://doi.org/10.1016/0022-5096(60)90013-2}{Yielding of steel sheets containing slits.}
\textit{J. Mech. Phys. Solids}~\textbf{8}, \mbox{100–104 (1960)}.

\bibitem{Newman1981}
Newman, J.~C., Jr.
\href{https://ntrs.nasa.gov/citations/19810009887}{A crack-closure model for predicting fatigue-crack growth under aircraft spectrum loading.}
NASA Technical Memorandum 81941 (NASA Langley Research Center, 1981).

\bibitem{Neuber1961}
Neuber, H.
\href{https://doi.org/10.1115/1.3641780}{Theory of stress concentration for shear-strained prismatical bodies with arbitrary nonlinear stress-strain law.}
\textit{J. Appl. Mech.}~\textbf{28}, \mbox{544–550 (1961)}.

\bibitem{Ince2013}
Ince, A. \& Glinka, G.
\href{https://doi.org/10.1177/0309324713477638}{A numerical method for elasto-plastic notch-root stress–strain analysis.}
\textit{J. Strain Anal. Eng. Des.}~\textbf{48}, \mbox{229–244 (2013)}.

\bibitem{Hertz1882}
Hertz, H.
\href{https://doi.org/10.1515/crll.1882.92.156}{Ueber die Berührung fester elastischer Körper.}
\textit{J. Reine Angew. Math.}~\textbf{92}, \mbox{156–171 (1882)}.

\bibitem{Chen2026}
Chen, L., Lim, C.~W. \& Chen, W.
\href{https://doi.org/10.1016/j.ijsolstr.2025.113695}{Indentation response of a finite-sized three-dimensional layered cylinder.}
\textit{Int. J. Solids Struct.}~\textbf{325}, \mbox{113695 (2026)}.

\bibitem{Mochizuki2018}
Mochizuki, M. \& Okano, S.
\href{https://doi.org/10.2355/isijinternational.ISIJINT-2017-306}{Effect of welding process conditions on angular distortion induced by bead-on-plate welding.}
\textit{ISIJ Int.}~\textbf{58}, \mbox{153–158 (2018)}.

\bibitem{Yang2025}
Yang, Y., Ji, Y., Möller, M. \& Ayas, C.
\href{https://doi.org/10.1016/j.ijheatmasstransfer.2025.127059}{Computational efficient process simulation of geometrically complex parts in metal additive manufacturing.}
\textit{Int. J. Heat Mass Transf.}~\textbf{248}, \mbox{127059 (2025)}.

\bibitem{Koiter1945}
Koiter, W.~T.
\href{https://resolver.tudelft.nl/uuid:a64b06fc-e3fb-4013-9641-eaea9f83d4ce}{Over de stabiliteit van het elastisch evenwicht.}
Doctoral thesis, Technische Hoogeschool Delft (1945).

\bibitem{Paris1963}
Paris, P. \& Erdogan, F.
\href{https://doi.org/10.1115/1.3656900}{A critical analysis of crack propagation laws.}
\textit{J. Basic Eng.}~\textbf{85}, \mbox{528–533 (1963)}.

\bibitem{Wheeler1972}
Wheeler, O.~E.
\href{https://doi.org/10.1115/1.3425362}{Spectrum loading and crack growth.}
\textit{J. Basic Eng.}~\textbf{94}, \mbox{181–186 (1972)}.

\bibitem{AFGROW}
AFGROW.
\href{https://www.afgrow.net/applications/dtdhandbook/sections/page5_2_1_2.aspx}{Retardation models.}
\textit{Handbook for Damage Tolerant Design}, §5.2.1.2, equations (5.2.7)–(5.2.7a).

\end{thebibliography}
\end{document}